\documentclass[10pt]{IEEEtaes}
\usepackage[T1]{fontenc}
\usepackage[utf8]{inputenc}
\usepackage{amsmath,amssymb}
\usepackage{graphicx}
\usepackage{cite}
\hypersetup{hidelinks}
\graphicspath{{figs/}}
\jvol{}\jnum{}\jmonth{}\paper{}\pubyear{}\doiinfo{}
\begin{document}
\title{Rebound Suppression Mechanisms of Particle-Filled Flexible Shells for Small Body Landings}
\author{Tongge Wen}
\affil{Xi'an Jiaotong University, Xi'an, China\\ Beijing Institute of Technology, Beijing, China}
\author{Xiangyuan Zeng}
\affil{Beijing Institute of Technology, Beijing, China}
\author{Guang-Kui Xu}
\affil{Xi'an Jiaotong University, Xi'an, China}
\author{Thorsten Pöschel, Sudeshna Roy}
\affil{Friedrich-Alexander Universität Erlangen-Nürnberg, Erlangen, Germany}
\author{Chengfei Yue}
\member{Member, IEEE}
\affil{Harbin Institute of Technology, Shenzhen, China}
\receiveddate{A portion of this work was presented at the 9th International Conference on Vibration Engineering (ICVE 2025) and a preliminary version has been made available on arXiv [2511.03449v1].\\
This work was supported in part by the National Natural Science Foundation of China (No. 12602527), in part by the China Postdoctoral Science Foundation (No. GZC20251282 and 2025M780854), in part by the Science and Application Research Project for the Tianwen-2 Mission (First Batch of Planetary Exploratolion Project, No. TW2-01-002), in part by the Natural Science Basic Research Plan in Shaanxi Province of China (No. 2025JC-QYCX-001), and in part by the Fundamental Research Funds for the Central Universities.}
\corresp{\textit{(Corresponding authors: Xiangyuan Zeng and Guang-Kui Xu).}}
\authoraddress{Tongge Wen is with Department of Engineering Mechanics, State Key Laboratory for Strength and Vibration of Mechanical Structures, School of Aerospace Engineering, Xi'an Jiaotong University, Xi'an 710049, China, and also with School of Automation, Beijing Institute of Technology, Beijing 100081, China, (e{-}mail: \href{mailto:wen.tongge@xjtu.edu.cn}{\nolinkurl{wen.tongge@xjtu.edu.cn}}). Xiangyuan Zeng is with School of Automation, Beijing Institute of Technology, Beijing 100081, China (e{-}mail: \href{mailto:zeng@bit.edu.cn}{\nolinkurl{zeng@bit.edu.cn}}). Guang{-}Kui Xu is with Department of Engineering Mechanics, State Key Laboratory for Strength and Vibration of Mechanical Structures, School of Aerospace Engineering, Xi\textquotesingle an Jiaotong University, Xi'an 710049, China (e{-}mail: \href{mailto:guangkuixu@mail.xjtu.edu.cn}{\nolinkurl{guangkuixu@mail.xjtu.edu.cn}}). Thorsten Pöschel and Sudeshna Roy are with the Institute for Multiscale Simulations, Friedrich{-}Alexander Universität Erlangen{-}Nürnberg, Cauerstraße 3, 91058 Erlangen, Germany (e{-}mail: \href{mailto:thorsten.poeschel@fau.de}{\nolinkurl{thorsten.poeschel@fau.de}} and \href{mailto:sudeshna.roy@fau.de}{\nolinkurl{sudeshna.roy@fau.de}}). Chengfei Yue is with Harbin Institute of Technology, Shenzhen, 518055 Shenzhen, China (e{-}mail: \href{mailto:yuechengfei@hit.edu.cn}{\nolinkurl{yuechengfei@hit.edu.cn}}).}
\markboth{WEN ET AL.}{REBOUND SUPPRESSION OF PARTICLE-FILLED SHELLS}
\maketitle
\newpage % Start the complete abstract in the right-hand title-page column.

\begin{abstract}
Ballistic landing on small bodies can experience rebound uncontrollably under microgravity, risking deviation, instrument damage, and compromised sampling. Inspired by the target marker of Hayabusa2 mission, flexible shells filled with particles can suppress rebound, yet the underlying dissipation mechanisms remain unclear. This study develops a coupled model of a deformable shell enclosing discrete particles and interacting with either a rigid plane or a granular bed. Parameterized simulations compare the impact response of rigid and flexible shells at different particle filling ratios. The calculated mechanical energy loss ratio exceeds 90\% for flexible shells, which is 25\%\textasciitilde43\% higher than that of rigid shells. Particle interactions influence the impact response of both shell types. In flexible shells, deformation prolongs contact and modifies particle confinement, sustaining particle--shell interactions, while shell damping also contributes to mechanical energy loss. These coupled effects reduce rebound. Additional parametric simulations examine the effects of shell stiffness and particle properties on the impact response of flexible shells. Upon impacting granular beds, shell velocity shows a two-stage decay, and axial compression is strongly suppressed. The final penetration depth follows a power law with an exponent of 0.18, lower than 1/3 for rigid solid spheres, highlighting the ability of the flexible shell and internal particles to soften the impact and lower inertial resistance. These findings reveal the intrinsic dissipation and dynamic behavior of flexible particle-filled shells, providing guidance for the design of particle dampers and flexible protective structures for planetary exploration.
\end{abstract}

\begin{IEEEkeywords}Granular dynamics; asteroids; low-velocity impact; flexible shell; particle damper.\end{IEEEkeywords}

\nocite{ref01,ref02,ref03,ref04,ref05,ref06,ref07,ref08,ref09,ref10,ref11,ref12,ref13,ref14,ref15,ref16,ref17,ref18,ref19,ref20,ref21,ref22,ref23,ref24,ref25,ref26,ref27,ref28,ref29,ref30,ref31,ref32}

\section{Introduction}

In small body exploration missions, landers typically employ a hard landing strategy to contact the target surface \cite{ref01}. This approach arises from the extremely low surface gravity of small bodies (approximately 10\textsuperscript{{-}3} to 10\textsuperscript{{-}5} \emph{g}) and the absence of a dense atmosphere, which precludes the use of thrusters or hovering to achieve stable soft landing \cite{ref02}. Therefore, hard landing remains one of the most practical engineering solutions \cite{ref03}. Nevertheless, microgravity imposes unique challenges. Although landing speeds are typically on the order of centimeters per second, the contact forces at impact can far exceed the lander's weight \cite{ref04,ref05,ref06,ref07} involving multiple rebounds by complicating precise landing near the intended touchdown area \cite{ref08,ref09}. For example, during the 2014 Rosetta mission, the Philae lander rebounded several times after brief contact with comet 67P and ultimately came to rest in a shadowed cliff crevice, approximately 1\,km from the designated site \cite{ref10}. The originally planned 60{-}day scientific observations lasted only around 60\,hours due to power depletion. This case highlights the inherent limitation of hard landing approaches under microgravity, where stable post-impact settling remains a critical challenge \cite{ref11,ref12,ref13}. An alternative strategy was demonstrated in the Hayabusa and Hayabusa2 missions, where target markers contained numerous small particles within an outer shell to reduce rebound after impact \cite{ref14,ref15}. The system energy is dissipated through the relative motion and collisions of the internal particles, thereby reducing the restitution of the overall system.

The mechanisms of a particle damper have been widely studied. Depending on excitation and filling conditions, granular materials can exhibit different motion regimes, including fluidized motion and collective collision states, which lead to different patterns of momentum transfer and energy dissipation \cite{ref16,ref17,ref18,ref19,ref20,ref21}. Particle properties and composition also affect damping performance. Varela-Rosales et al. \cite{ref22} showed that mixtures of two particle sizes can significantly alter energy dissipation compared with monodisperse systems. More recently, Badri et al. \cite{ref23} investigated particle size mixtures in a deformable structure using a coupled finite element and discrete element method, and demonstrated that the particle size composition affects the damping response of the coupled system. Related studies have also considered granular materials interacting with deformable membranes \cite{ref24,ref25,ref26}. However, these studies mainly focus on vibration attenuation under sustained or prescribed excitation, whereas low-velocity impact of deformable particle-filled shells under microgravity remains less explored.

Studies more directly related to low-gravity impact have mainly focused on rigid particle-filled shells. Kusumoto et al. \cite{ref27} modeled the target marker used in the Hayabusa2 mission, which contained particles within a rigid outer shell, and identified the product of particle number and particle radius squared as a key parameter governing energy dissipation. They also considered hollow particles and validated the model through two-dimensional simulations and experiments. Guo et al. \cite{ref28} extended this work to three dimensional discrete element simulations of rigid particle--filled shells impacting granular beds. Their results highlighted the role of internal particle dynamics in rebound suppression.

Nevertheless, existing studies of particle damping for small body impact have mainly considered rigid outer shells. A deformable shell introduces additional coupling between shell deformation and internal particle motion. Shell deformation changes particle confinement and motion, while particle--shell interactions in turn modify the shell response. How this coupling affects rebound suppression during low{-}gravity impact remains unclear.

Motivated by this gap, the present study investigates the rebound suppression mechanisms of particle-filled flexible shells during low--velocity impact under microgravity. A coupled flexible shell--particle model is developed to capture the interactions between shell deformation and internal granular dynamics, with the flexible shell represented by a spring--mass model. Using this model, we systematically compare the impact dynamics of flexible and rigid particle--filled shells, examine how shell stiffness, particle filling ratio, and particle properties affect rebound and mechanical energy loss, and characterize the dynamic responses associated with shell deformability. The remainder of this paper is organized as follows. Section II introduces the coupled dynamic model, including shell mechanics, particle--particle and particle--shell interactions, and numerical implementation. Section III presents parametric simulation results, analyzes the influence of key parameters on rebound and mechanical energy loss, and compares flexible shell impacts on rigid planes and granular beds. Section IV concludes the paper.

\section{Dynamic modeling of particle dampers}

\subsection{ Problem formulation}

Particle dampers are passive devices that dissipate mechanical energy through the motion and collisions of enclosed granular materials. The deformability of the shell introduces additional degrees of freedom and allows dynamic interaction between shell deformation and internal particle motion. As illustrated in Fig. 1, the shell deforms during impact, while the enclosed particles redistribute and interact with the shell. This figure also shows the corresponding deformation ratio of the flexible shell, which describes the spatial distribution of shell stretching and compression during impact. This coupled system involves three types of contact interactions: particle--particle, particle--shell, and shell--boundary interactions. Together, these interactions govern the transfer and dissipation of mechanical energy during impact.

Both linear and nonlinear contact laws are used in discrete element method. In the present study, the Hertz--Mindlin nonlinear model is adopted to capture the overlap--dependent normal contact response and tangential frictional behavior. The equation is given as follows \cite{ref29}:

\begin{equation}\label{eq:1}
\left\{\begin{aligned}
\boldsymbol F_n&=-\tfrac43\sqrt{r_{\rm eff}}E_{\rm eff}\delta_n^{3/2}\boldsymbol e_n
+2A_n\sqrt{r_{\rm eff}\delta_n}E_{\rm eff}\boldsymbol u_n,\\
\boldsymbol F_t&=-\min\!\left(\mu|\boldsymbol F_n|,\,8\sqrt{r_{\rm eff}\delta_n}G_{\rm eff}\delta_t\right.\\
&\qquad\left.{}+2A_n\sqrt{r_{\rm eff}\delta_n}E_{\rm eff}u_t\right)\boldsymbol e_t.
\end{aligned}\right.
\end{equation}

\begin{figure*}[!t]
\centering

\includegraphics[width=0.94\linewidth]{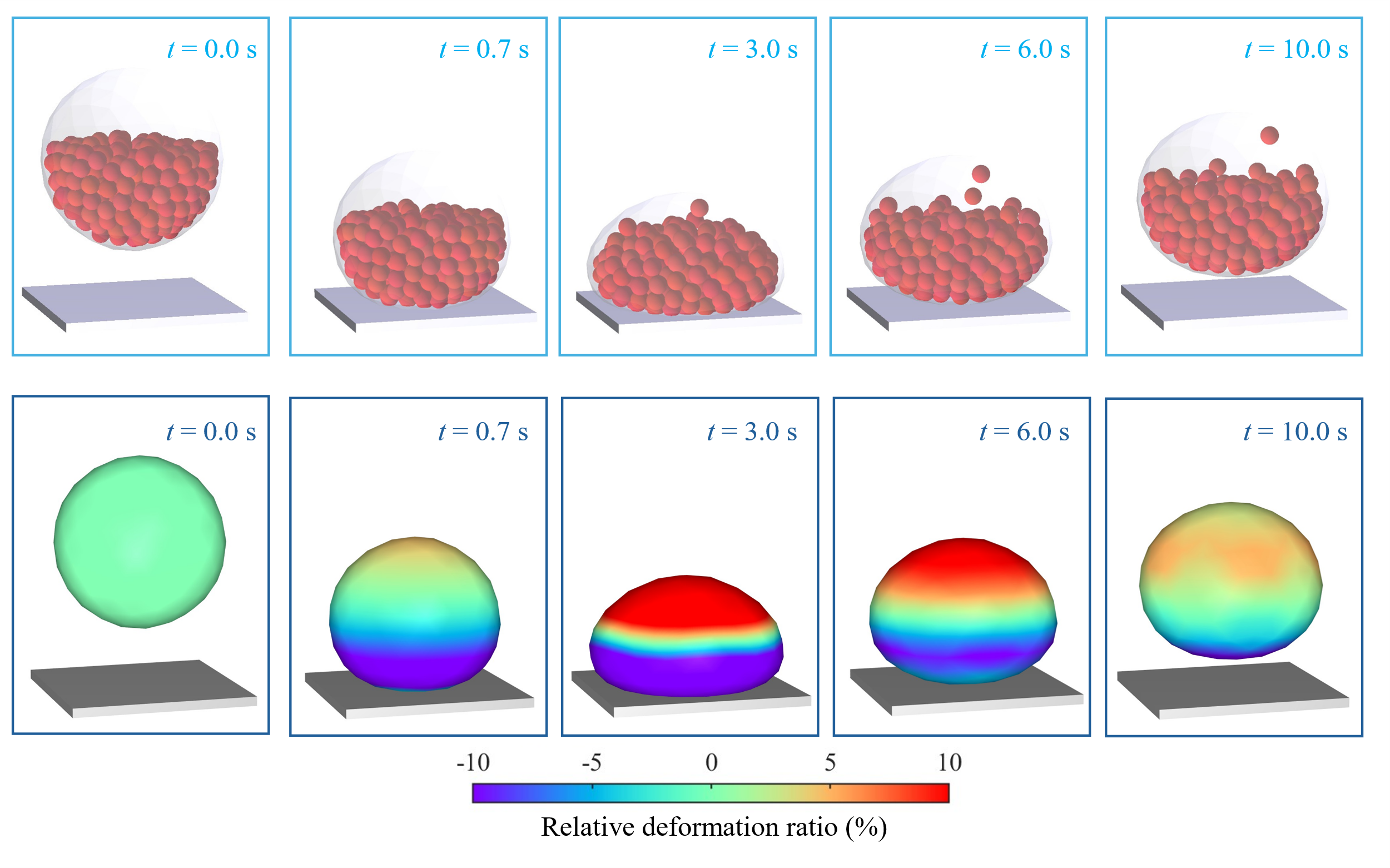}
\par

\caption{Impact process of the flexible shell{-}based particle damper and the corresponding spatial distribution of the shell deformation ratio.}

\label{fig:1}
\end{figure*}

These models employ nonlinear springs, viscous dashpots, and frictional sliders to represent the normal and tangential interactions, denoted by the subscripts n and t, respectively. Here, \emph{\ensuremath{\delta}}\textsubscript{n} denotes the normal overlap between interacting particles \emph{i} and \emph{j}, \emph{{e}}\textsubscript{n} is the normal unit vector, and \emph{u}\textsubscript{n} is the relative normal velocity. The parameter \emph{A}\textsubscript{n} is the dissipative constant. The friction coefficient is denoted by \emph{\ensuremath{\mu}}, \emph{\ensuremath{\delta}}\textsubscript{t} represents the accumulated tangential displacement accounting for the contact history, \emph{{e}}\textsubscript{t} is the tangential unit vector, and \emph{u}\textsubscript{t} is the relative tangential velocity. The effective radius \emph{r}\textsubscript{eff} is defined as $r_{\rm eff}=r_i r_j/(r_i+r_j)$, where \emph{r\textsubscript{i}} and \emph{r\textsubscript{j}} are the radii of the particles \emph{i} and \emph{j}, respectively. The effective Young's modulus \emph{E}\textsubscript{eff} and effective shear modulus \emph{G}\textsubscript{eff} are defined as $E_{\rm eff}=E/[2(1-\nu^2)]$ and $G_{\rm eff}=E/[4(2-\nu)(1+\nu)]$ through Young's modulus \emph{E} and Poisson's ratio \emph{\ensuremath{\nu}}. In addition to these contact forces, rolling and torsional resistances are incorporated to account for particle shape effects and rotational energy dissipation, which can be represented by using the shape parameter \emph{\ensuremath{\beta}}. These resistance models are widely adopted in discrete element method simulations and can be found in previous studies \cite{ref30}. The mechanical representation of the flexible shell is described in Section II.B, and its coupling with particle dynamics is detailed in Section II.C. The evolution of shell deformation and particle energy dissipation, as illustrated in Fig. 1, will be quantitatively analyzed in Section III.

\subsection{Spring-mass discretization and mechanical formulation of the flexible shell}

Unlike rigid bodies, flexible shells undergo significant geometric deformation under external loading and exhibit nonlinear dynamic responses involving stretching and bending, as illustrated in Fig. 1. Finite element shell formulations can resolve stress and strain distributions and can account for large deformation and contact through appropriate nonlinear formulations and contact algorithms \cite{ref23}. Such formulations are particularly suitable when the detailed continuum--level information on the shell response is required. In the present study, however, the main interest lies in the overall impact response, shell deformation, particle rearrangement, and energy loss rather than in resolving detailed stress and strain fields within the shell. The flexible shell is therefore represented using a spring--mass model, in which stretching and bending are described through local interactions between neighboring nodes and facets. Both the shell nodes and the discrete particles are advanced through their equations of motion within an explicit dynamic procedure. This discrete representation allows particle--shell contact forces to be directly applied to the corresponding shell nodes and provides a convenient formulation for simulating repeated particle--shell interactions and shell deformation during impact.

As shown in Fig. 2, the shell is represented by a triangular mesh, with lumped masses assigned to the mesh vertices. Elastic elements connecting adjacent vertices

\begin{figure*}[!t]
\centering

\includegraphics[width=0.94\linewidth]{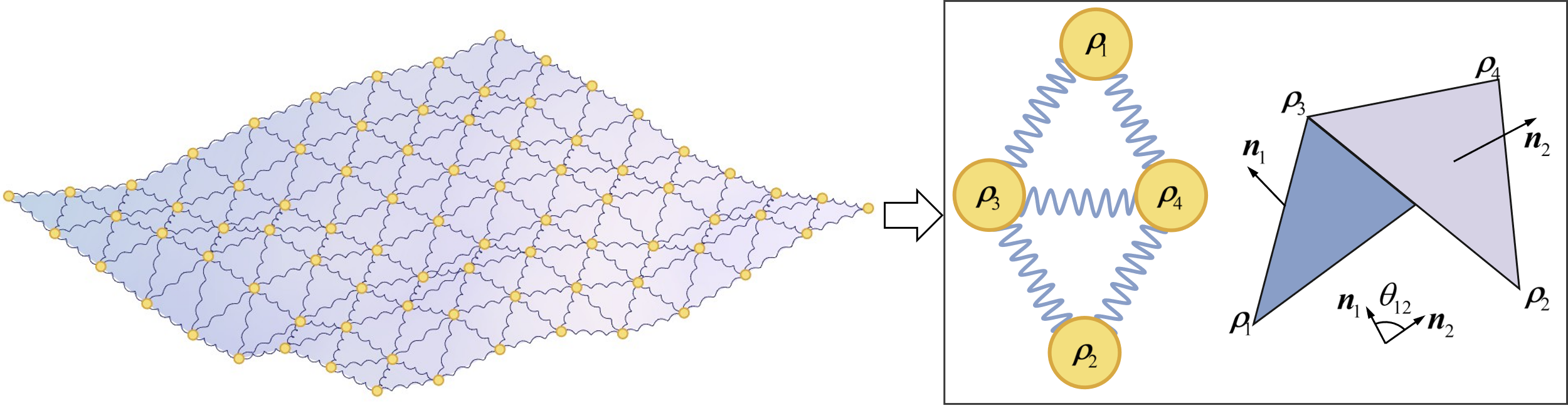}
\par

\caption{Discretized spring--mass representation of the flexible shell.}

\label{fig:2}
\end{figure*}

describe the in plane stretching of the shell, while bending is represented by changes in the dihedral angles between neighboring triangular faces. The positions of the mesh vertices evolve under the applied forces, allowing the mesh geometry to change with the shell deformation. In this formulation, particle contact forces can be transferred to the corresponding mesh vertices, and the updated vertex positions define the deformed shell geometry for subsequent contact calculations. This treatment provides a direct way of coupling shell deformation with particle dynamics. Within the spring--mass model, the tensile interaction between adjacent nodes is represented by a spring--dashpot element to account for both elastic deformation and energy dissipation. For a given edge connecting nodes \emph{i} and \emph{j}, the tensile force acted on the vertex \emph{i} is expressed as \cite{ref25,ref26}

\begin{equation}\label{eq:2}
\boldsymbol F_{ij}^{\rm tensile}=-\left[k_s\left(|\boldsymbol\rho_{ij}|-|\boldsymbol\rho_{ij}^0|\right)+2\gamma_s\sqrt{k_s m_{ij}}\dot\rho_{ij}\right]\hat{\boldsymbol\rho}_{ij}.
\end{equation}

where \emph{k}\textsubscript{s} is the tensile spring stiffness of the edge connecting adjacent nodes \emph{i} and \emph{j}, \emph{\ensuremath{\gamma}}\textsubscript{s} is the dimensionless damping ratio, and $m_{ij}=m_i m_j/(m_i+m_j)$ is the effective mass of the two nodes, where \emph{m\textsubscript{i}} and \emph{m\textsubscript{j}} are their lumped masses respectively. The vector $\boldsymbol\rho_{ij}=\boldsymbol\rho_j-\boldsymbol\rho_i$ points from node \emph{i} to \emph{j}. Accordingly, $|\boldsymbol\rho_{ij}|$ and $|\boldsymbol\rho_{ij}^0|$ are the current and initial lengths of the edge, $\dot\rho_{ij}$ is the rate of change of its length, and $\hat{\boldsymbol\rho}_{ij}$ is the unit vector along the edge. The first term in Eq. (2) represents the elastic restoring force, whereas the second term represents viscous dissipation associated with the relative motion of the adjacent nodes. For a linear spring{-}dashpot element, the dimensionless damping ratio \emph{\ensuremath{\gamma}}\textsubscript{s} can be related to the restitution coefficient \emph{e}\textsubscript{s} by

\begin{equation}
\label{eq:3}
\gamma_s=-\frac{\ln e_s}{\sqrt{\pi^2+(\ln e_s)^2}}
\end{equation}

The bending stiffness is associated with edges shared by two adjacent triangular elements, denoted as \emph{{\ensuremath{\rho}}}\textsubscript{1}, \emph{{\ensuremath{\rho}}}\textsubscript{2}, \emph{{\ensuremath{\rho}}}\textsubscript{3}, and \emph{{\ensuremath{\rho}}}\textsubscript{4} in Fig. 2. Vertices \emph{{\ensuremath{\rho}}}\textsubscript{3} and \emph{{\ensuremath{\rho}}}\textsubscript{4} form the shared edge, while \emph{{\ensuremath{\rho}}}\textsubscript{1} and \emph{{\ensuremath{\rho}}}\textsubscript{2} are the opposite vertices. The normal vectors of the two adjacent triangular elements are denoted by \emph{{n}}\textsubscript{1} and \emph{{n}}\textsubscript{2}, and the dihedral angle between the triangles is expressed by \emph{\ensuremath{\theta}}\textsubscript{12}. In this way, the relative orientation of the two triangles can be fully described. The bending force on each vertex \emph{i} (\emph{i} = 1, 2, 3, 4) is then expressed in a viscoelastic form \cite{ref25,ref26}:

\begin{equation}
\label{eq:4}
\begin{aligned}
\boldsymbol{F}_i^{\mathrm{bend}}={}&-k_e\frac{|\boldsymbol{\rho}_4-\boldsymbol{\rho}_3|^2}{|\boldsymbol{n}_1|+|\boldsymbol{n}_2|}
\left(\sin\frac{\theta_{12}}2-\sin\frac{\theta_{12}^{0}}2\right)\boldsymbol{u}_i\\
&-\gamma_e|\boldsymbol{\rho}_4-\boldsymbol{\rho}_3|\dot{\theta}_{12}\boldsymbol{u}_i.
\end{aligned}
\end{equation}

where \emph{k}\textsubscript{e} is the bending stiffness, and \emph{\ensuremath{\gamma}}\textsubscript{e} is the bending damping parameter. The quantities $\theta_{12}$ and $\theta_{12}^0$ are the current and initial dihedral angles between the two triangles, \emph{{u}\textsubscript{i}} denotes a linear combination of the normal directions of adjacent triangular facets, and $\dot\theta_{12}$ is the rate of change of the angle related to the velocity of the vertices \emph{{v}\textsubscript{i}}. Then \emph{{u}\textsubscript{i }}and $\dot\theta_{12}$ can be expressed as

\begin{equation}
\label{eq:5}
\left\{\begin{aligned}
\boldsymbol{u}_1&=|\boldsymbol{\rho}_4-\boldsymbol{\rho}_3|\frac{\boldsymbol{n}_1}{|\boldsymbol{n}_1|^2},\\
\boldsymbol{u}_2&=|\boldsymbol{\rho}_4-\boldsymbol{\rho}_3|\frac{\boldsymbol{n}_2}{|\boldsymbol{n}_2|^2},\\
\boldsymbol{u}_3&=\frac{(\boldsymbol{\rho}_1-\boldsymbol{\rho}_4)\cdot(\boldsymbol{\rho}_4-\boldsymbol{\rho}_3)\boldsymbol{n}_1}{|\boldsymbol{\rho}_4-\boldsymbol{\rho}_3|\,|\boldsymbol{n}_1|^2}\\
&\quad+\frac{(\boldsymbol{\rho}_2-\boldsymbol{\rho}_4)\cdot(\boldsymbol{\rho}_4-\boldsymbol{\rho}_3)\boldsymbol{n}_2}{|\boldsymbol{\rho}_4-\boldsymbol{\rho}_3|\,|\boldsymbol{n}_2|^2},\\
\boldsymbol{u}_4&=\frac{(\boldsymbol{\rho}_1-\boldsymbol{\rho}_3)\cdot(\boldsymbol{\rho}_4-\boldsymbol{\rho}_3)\boldsymbol{n}_1}{|\boldsymbol{\rho}_4-\boldsymbol{\rho}_3|\,|\boldsymbol{n}_1|^2}\\
&\quad+\frac{(\boldsymbol{\rho}_2-\boldsymbol{\rho}_3)\cdot(\boldsymbol{\rho}_4-\boldsymbol{\rho}_3)\boldsymbol{n}_2}{|\boldsymbol{\rho}_4-\boldsymbol{\rho}_3|\,|\boldsymbol{n}_2|^2},\\
\dot{\theta}_{12}&=\boldsymbol{u}_1\cdot\boldsymbol{v}_1+\boldsymbol{u}_2\cdot\boldsymbol{v}_2+\boldsymbol{u}_3\cdot\boldsymbol{v}_3+\boldsymbol{u}_4\cdot\boldsymbol{v}_4.
\end{aligned}\right.
\end{equation}

\subsection{ Contact mechanics modeling of flexible shell-particle interactions}

This section describes how a particle--shell contact is detected on a triangular shell facet and how the corresponding interaction force is computed. The shell is represented by a triangular mesh, and methods for detecting potential contacts between particles and the mesh will be discussed in Section II.D. Here, we assume that a particle has already been identified as being near a triangular facet of the mesh, and the goal is to determine the closest point on this triangle to the particle and further compute the contact force between the triangular facet and the particle.

Let the three vertices of the triangle be \emph{{\ensuremath{\rho}}\textsubscript{i}} (\emph{i} = 1, 2, 3), and let the particle position be \emph{{p}}. The closest point \emph{{q}} on the triangle to the particle can be defined as

\begin{equation}
\label{eq:6}
\boldsymbol{q}=\mathop{\arg\min}_{i=1,2,3}|\boldsymbol{p}-\boldsymbol{\rho}_i|
\end{equation}

The edge vectors of the triangle and the vectors from the vertices to the particle are defined by

\begin{equation}
\label{eq:7}
\begin{aligned}\boldsymbol{e}_{12}&=\boldsymbol{\rho}_2-\boldsymbol{\rho}_1,\quad
\boldsymbol{e}_{13}=\boldsymbol{\rho}_3-\boldsymbol{\rho}_1,\\
\boldsymbol{v}_i&=\boldsymbol{p}-\boldsymbol{\rho}_i\quad(i=1,2,3).
\end{aligned}
\end{equation}

The relative positions of the particle and the triangle can then be assessed using the dot products

\begin{equation}
\label{eq:8}
s_i=\boldsymbol{e}_{12}\cdot\boldsymbol{v}_i,\quad t_i=\boldsymbol{e}_{13}\cdot\boldsymbol{v}_i\quad(i=1,2,3)
\end{equation}

Based on these projections, three auxiliary quantities are defined to facilitate the determination of the closest point:

\begin{equation}
\label{eq:9}
\begin{aligned}v_a&=s_2t_3-s_3t_2,\quad v_b=s_3t_1-s_1t_3,\\ v_c&=s_1t_2-s_2t_1.\end{aligned}
\end{equation}

The closest point on a triangular shell element depends on which of three regions the particle lies in relative to the triangle. If the particle is closest to a vertex, the nearest point is that vertex, \emph{{\ensuremath{\rho}}}\textsubscript{1}, \emph{{\ensuremath{\rho}}}\textsubscript{2} or \emph{{\ensuremath{\rho}}}\textsubscript{3}. If the particle lies above the perpendicular projection of an edge, the closest point lies along that edge and can be obtained by linear interpolation along the edge vectors:

\begin{equation}
\label{eq:10}
\left\{\begin{aligned}
\boldsymbol{q}_{12}&=\boldsymbol{\rho}_1-\frac{s_1}{s_1-s_2}\boldsymbol{e}_1,\\
\boldsymbol{q}_{13}&=\boldsymbol{\rho}_1-\frac{t_1}{t_1-t_3}\boldsymbol{e}_2,\\
\boldsymbol{q}_{23}&=\boldsymbol{\rho}_2+\frac{t_2-s_2}{(t_2-s_2)+(s_3-t_3)}(\boldsymbol{\rho}_3-\boldsymbol{\rho}_2).
\end{aligned}\right.
\end{equation}

If the particle projects inside the triangle, i.e., none of the above edge conditions are satisfied, the closest point can instead be expressed as a barycentric combination of the triangle vertices:

\begin{equation}
\label{eq:11}
\boldsymbol{q}=\boldsymbol{\rho}_1+\frac{v_b}{v_a+v_b+v_c}\boldsymbol{e}_{12}
+\frac{v_c}{v_a+v_b+v_c}\boldsymbol{e}_{13}
\end{equation}

Once the closest point \emph{{q}} on the triangle has been determined, the distance between the particle and the triangle can be evaluated as the magnitude of the vector from the particle center to \emph{{q}}, i.e., $d=|\boldsymbol p-\boldsymbol q|$. A contact is considered to occur if the distance is less than or equal to the particle radius. If this condition is satisfied, the particle is in contact with the triangle, and \emph{{q}} serves as the contact point, and the contact normal vector $\boldsymbol e_n=(\boldsymbol p-\boldsymbol q)/d$ in Eq. (1) can be determined. The contact force between the particle and the triangle is then computed using Eq. (1). To transfer this force to the shell, it is distributed to the triangle vertices according to the contact region: if the contact occurs at a vertex, the entire force is applied to that vertex; if the contact occurs along an edge, the force is distributed between the two vertices defining the edge in proportion to their relative distances along the edge; and if the contact occurs within the face, the force is distributed to the three vertices using barycentric weights corresponding to \emph{{q}}. After all particle{-}triangle contact forces have been computed and applied to the vertices, they are added to the shell's intrinsic tensile and bending forces defined in Eq. (2) and (4) of Section II.B. The equations of motion for each vertex are then integrated using the velocity-Verlet scheme, allowing the shell deformation to evolve dynamically under the combined effect of its elasticity and the particle interactions.

\subsection{Numerical implementation and contact detection}

For the deformable shell--particle system, contact searching is implemented using axis--aligned bounding boxes together with a structured grid indexing scheme. The computational domain is partitioned into uniform cubic cells using a classical cell--linked list method \cite{ref31}, where each cell stores the indices of particles it contains. The grid size is selected according to the maximum particle diameter and the expected shell deformation to balance contact search efficiency and accuracy. Since the shell deforms continuously, its spatial representation changes over time. Each shell vertex moves under the combined action of two contributions: contact forces exerted by the internal particles, and internal tensile and bending forces of the shell itself. This changes the positions and orientations of the triangular facets, so their axis--aligned bounding boxes must be updated at every time step to reflect the current shell geometry.

As illustrated in Fig. 3(a), the axis--aligned bounding boxes enclose the triangular facets of the deformable shell. Each triangle is mapped to the background grid cells intersected by its axis--aligned bounding box, while particles are indexed in the same grid according to their spatial positions and bounding boxes. Figure 3(b) provides a simplified two-dimensional illustration of this procedure. The gray background represents the structured grid; the blue triangle denotes a shell facet, and the blue outline its axis--aligned bounding box. The green cells mark the region covered by the triangle's bounding box. Orange particles are those whose bounding boxes overlap that of the triangle, while gray particles are those whose bounding boxes do not.

\begin{figure}[!t]
\centering

\includegraphics[width=0.94\linewidth]{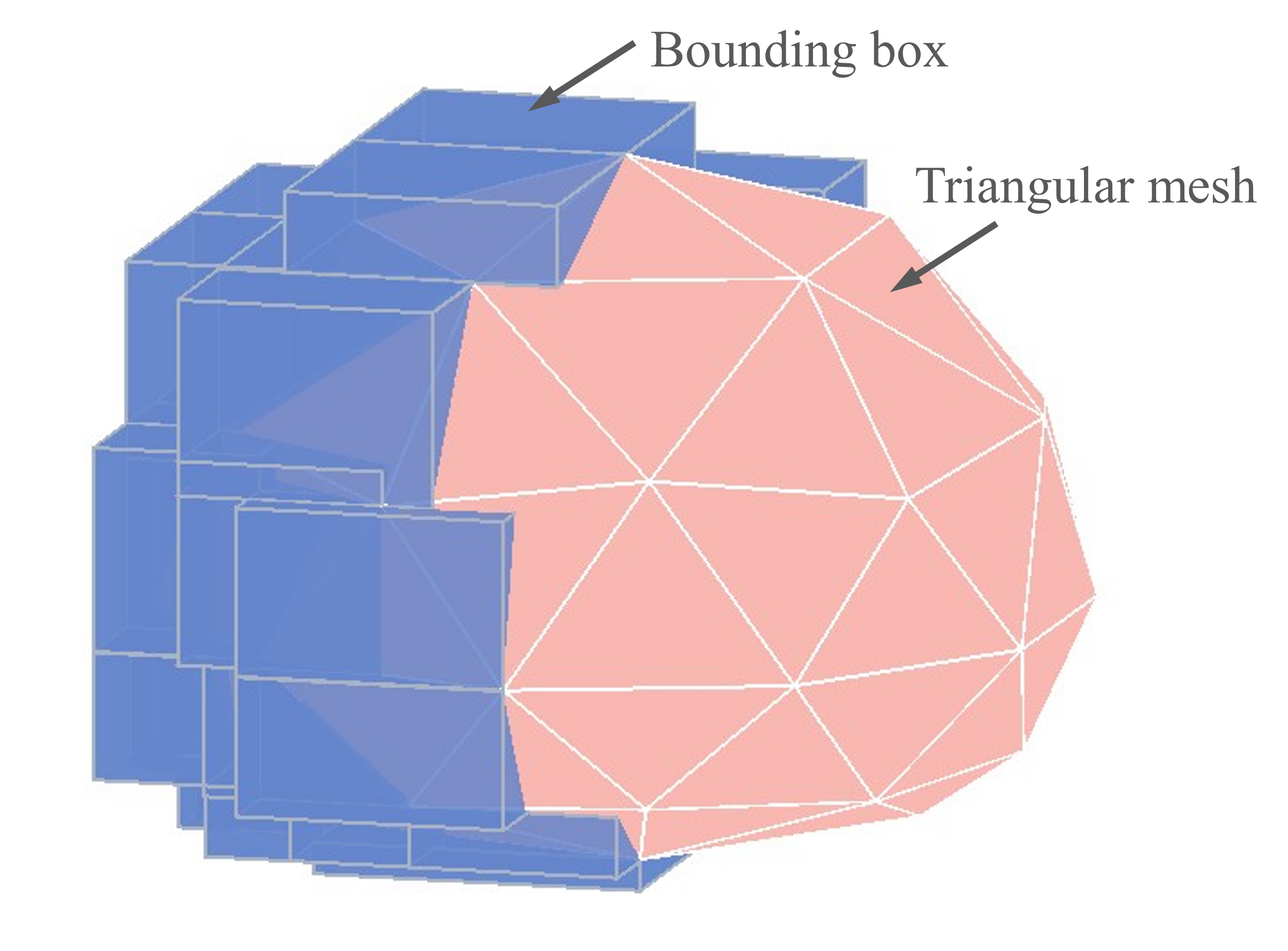}
\par

(a) Three{-}dimensional view of the shell triangular mesh with axis{-}aligned bounding boxes.
\par

\includegraphics[width=0.94\linewidth]{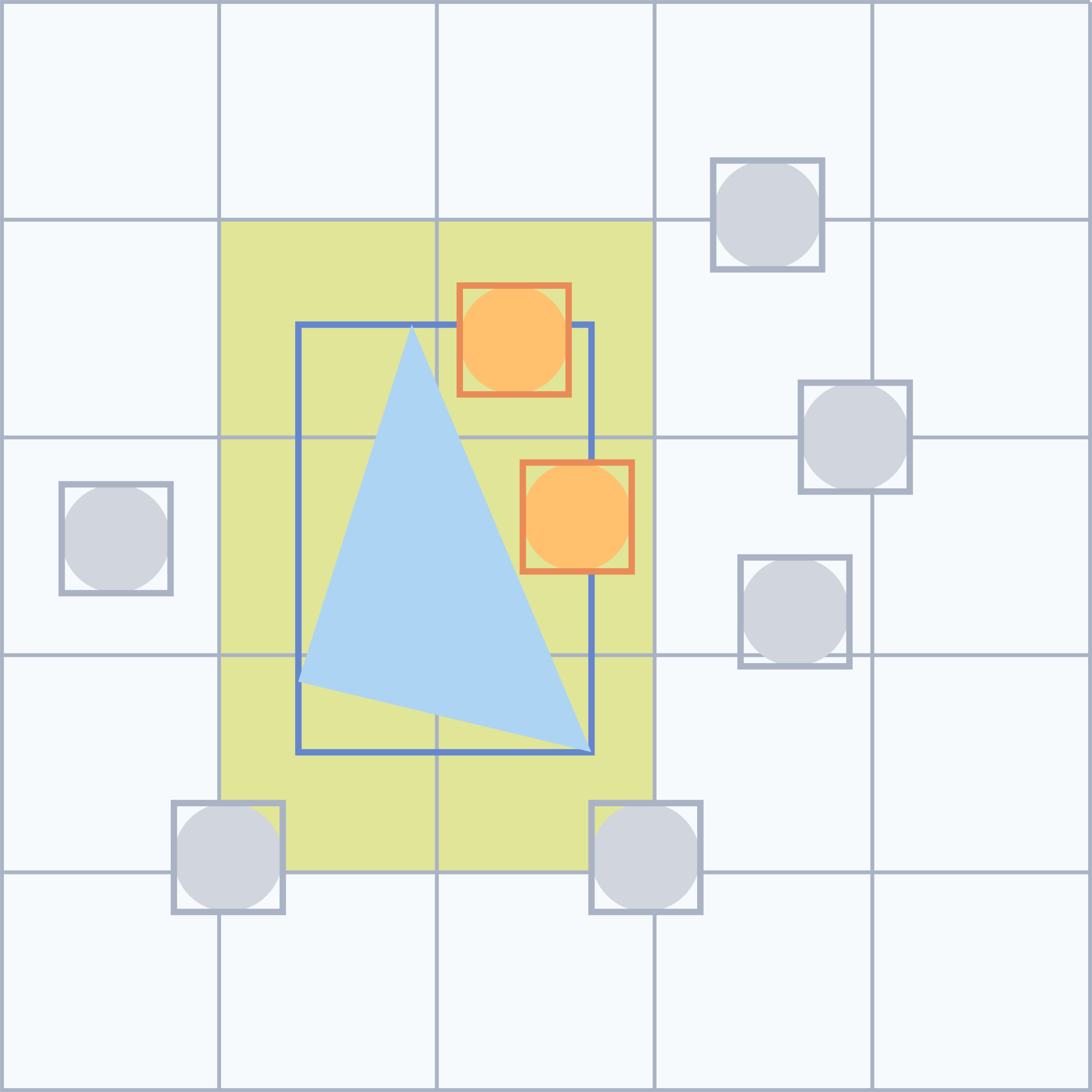}
\par

(b) Simplified two{-}dimensional schematic showing the mapping of triangles and particles to background grid cells.
\par

\caption{Illustration of the flexible shell mesh and spatial indexing for contact search.}

\label{fig:3}
\end{figure}

In the present implementation, the search is performed from the particle side: for each particle, the grid cells overlapping its axis--aligned bounding box are searched to retrieve nearby triangular facets. Potential particle--triangle contact pairs are then identified through axis--aligned bounding box intersection tests, which filter out geometrically irrelevant triangles before the detailed contact calculations. Since a triangular facet may span multiple grid cells, the same particle--facet pair can be retrieved more than once; such duplicates are removed before the contact calculation. For the remaining candidates, the closest point calculation described in Section II.C is performed to determine the actual contact condition and the corresponding interaction force. The resulting forces are distributed to the shell vertices according to the contact locations and incorporated into the equations of motion of the flexible shell. This procedure is repeated at every time step, so the evolving interactions between the deformable shell and internal particles are resolved throughout the impact process.

\section{Impact response and drag-reduction mechanisms of particle-filled shells}

\subsection{Comparative analysis of impact dynamics in flexible and rigid particle-filled shells}A comparative study is performed between rigid and flexible particle{-}filled shells to investigate the influence of structural flexibility on impact behavior. The particle filling ratio is varied from 10\% to 50\% to represent different granular configurations, while the particle size, shell radius, material properties, impact speed, and gravitational acceleration remain unchanged among all cases. The gravitational acceleration is 1\ensuremath{\times}10\textsuperscript{{-}4} m/s\textsuperscript{2}, and the shells impact the ground vertically at a speed of 20.0 cm/s, simulating low{-}velocity hard landings on the surface of a small body. The radii of the flexible and rigid shells are both 10.0 cm, and the radii of the internal filling particles are 1.0 cm. The particle material density, Young's modulus, and Poisson's ratio are set to be \emph{\ensuremath{\rho}}\textsubscript{p} = 2.0 \ensuremath{\times} 10\textsuperscript{3} kg/m\textsuperscript{3}, \emph{E} = 2.0 \ensuremath{\times} 10\textsuperscript{7} Pa, and \emph{\ensuremath{\nu}} = 0.2, respectively. The interparticle friction coefficient is \emph{\ensuremath{\mu}} = 0.2, and the shape parameter \emph{\ensuremath{\beta}} is 0.5. The normal dissipative constant in the particle contact model is \emph{A}\textsubscript{n} = 2.0 \ensuremath{\times} 10\textsuperscript{-3} s. The flexible shell is discretized into a spring--mass triangular mesh consisting of 162 vertices and 320 triangular faces. The tensile strength \emph{k}\textsubscript{s} is set to 50 N/m and 500 N/m, and the bending strength \emph{k}\textsubscript{e} is set to 50 N\ensuremath{\cdot}m and 500 N\ensuremath{\cdot}m, respectively. This treatment is physically equivalent to assuming that the membrane material is an isotropic linear elastic thin shell, where bending stiffness is of the same order of magnitude as its tensile stiffness. A relatively low reference coefficient of restitution \emph{e}\textsubscript{s} = 0.2 is adopted to represent the assumed strong damping of the flexible shell. According to the linear spring--dashpot relation in Eq. (3), this gives a dimensionless damping ratio of \emph{\ensuremath{\gamma}}\textsubscript{s} = 0.46. The bending damping coefficient is set to be \emph{\ensuremath{\gamma}}\textsubscript{e} = 0.46 N\ensuremath{\cdot}s, in order to account for viscous dissipation associated with shell bending. For comparison, the rigid shell is treated as a spherical geometric constraint without discretization. The contact forces between the rigid shell and particles, as well as between the shell and ground, are computed using Eq. (1). The rigid shell adopts the same material parameters as the particles. Contact detection is based on the relative positions of particle and shell centers. Although the filling ratio varies, the total particle mass is kept constant so that all cases possess the same total impact energy. This configuration enables a direct comparison of how structural compliance influences energy loss during impact. For the particle dynamics, the Rayleigh time is estimated as $t_R=\pi r_p\sqrt{\rho_p/G}/(0.1631\nu+0.8766)$, where \emph{r}\textsubscript{p}, \emph{\ensuremath{\rho}}\textsubscript{p}, \emph{G}, and \emph{\ensuremath{\nu}} are the particle radius, density, shear modulus, and Poisson's ratio, respectively \cite{ref32}. Based on the particle properties used in this study, the Rayleigh time is approximately 5.35\ensuremath{\times}10\textsuperscript{{-}4} s. The time step during the simulation is set to be 1\ensuremath{\times}10\textsuperscript{{-}4} s, which is smaller than the Rayleigh time and keeps the maximum particle overlap below 1\% of the particle radius during the simulations. For the spring--mass shell, the same time step is used to resolve the tensile and bending deformation during impact. The initial particle configurations inside the shells are generated according to the prescribed filling ratios. For filling ratios ranging from 10\% to 30\%, spherical particles are randomly placed inside the shell cavity without initial overlap and then relaxed under the gravitational field until the translational speed of every particle falls below 10\textsuperscript{-10} m/s and the magnitude of its angular velocity falls below 10\textsuperscript{-10} rad/s. For filling ratios from 40\% to 50\%, a packed granular assembly is first generated, from which a spherical region corresponding to the shell cavity is extracted and inserted into the shell. The particles are then relaxed under gravity by using the same stability criterion to obtain the initial configuration before impact.

Figure 4(a) shows the time evolution of the mechanical energy loss ratio for the rigid shell and a representative flexible shell with stiffness parameters \emph{k}\textsubscript{s} = 500 N/m and \emph{k}\textsubscript{e} = 500 N\ensuremath{\cdot}m. The energy loss ratio E\textsubscript{loss} is calculated from the reduction in the mechanical energy accounted for in the calculation, relative to its initial value. This energy includes the translational and rotational kinetic energies of the particles, their gravitational potential energy, and the translational kinetic, gravitational potential, and elastic potential energies of the shell. The mechanical energy loss ratio generally increases with filling ratio for both flexible and rigid shells. For the rigid shell, however, the values at filling ratios of 10\% and 20\% are nearly identical. Both cases correspond to relatively sparse granular configurations, where particle--particle and particle--shell interactions remain limited during the short impact process. The increase in particle number from 10\% to 20\% therefore does not obviously increase the mechanical energy loss. In addition to the case shown in Fig. 4(a), further simulations are conducted for a softer flexible shell with \emph{k}\textsubscript{s} = 50 N/m and \emph{k}\textsubscript{e} = 50 N\ensuremath{\cdot}m. For both stiffness values of the flexible shell, the mechanical energy loss rate consistently exceeds 90\%, whereas that of the rigid shell ranges from 47\% to 65\%. These results demonstrate that the shell deformability significantly increases the reduction in tracked mechanical energy during impact.

\begin{figure}[!t]
\centering

\includegraphics[width=0.94\linewidth]{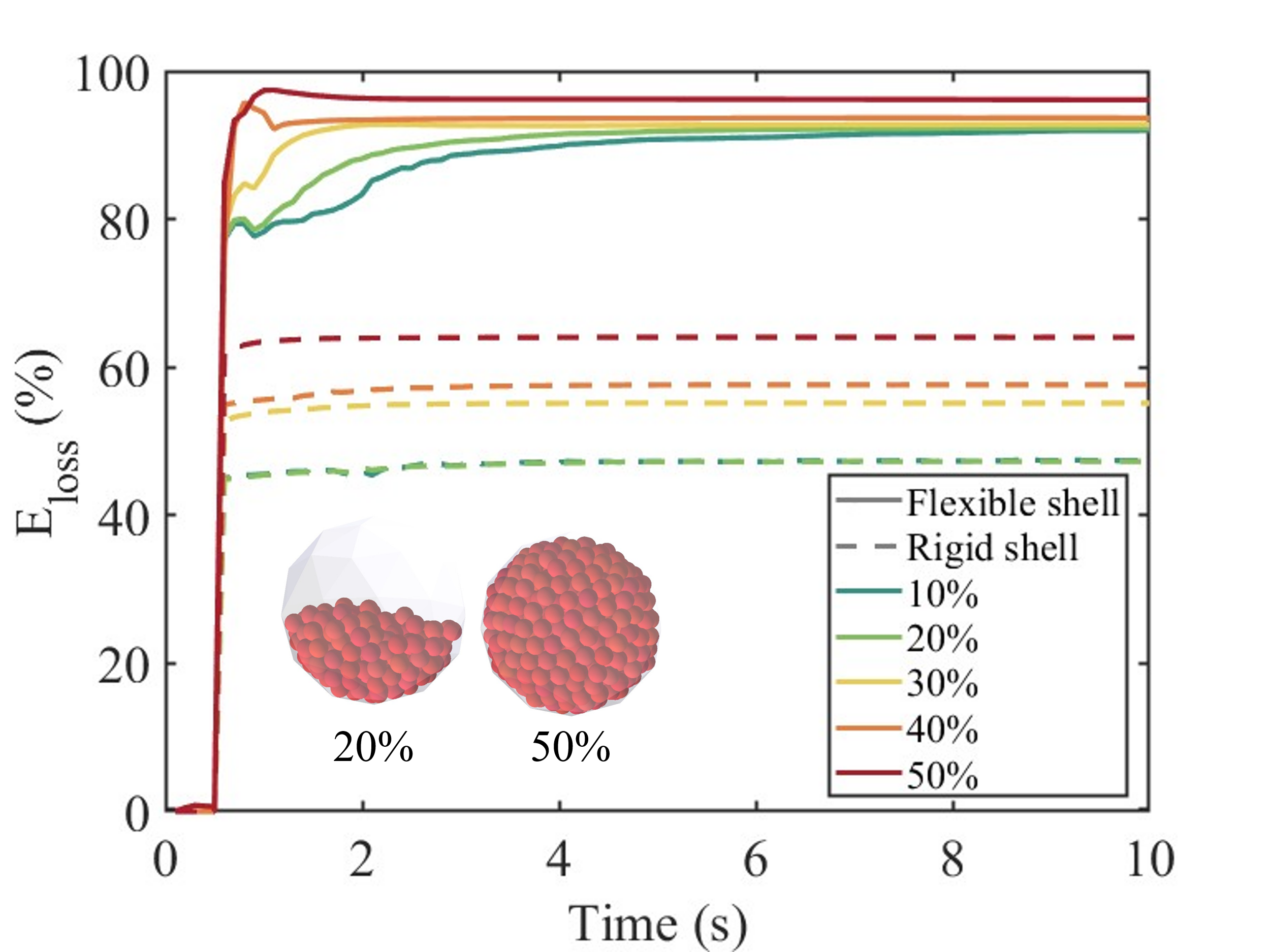}
\par

(a) Time evolution of the mechanical energy loss ratio.
\par

\includegraphics[width=0.94\linewidth]{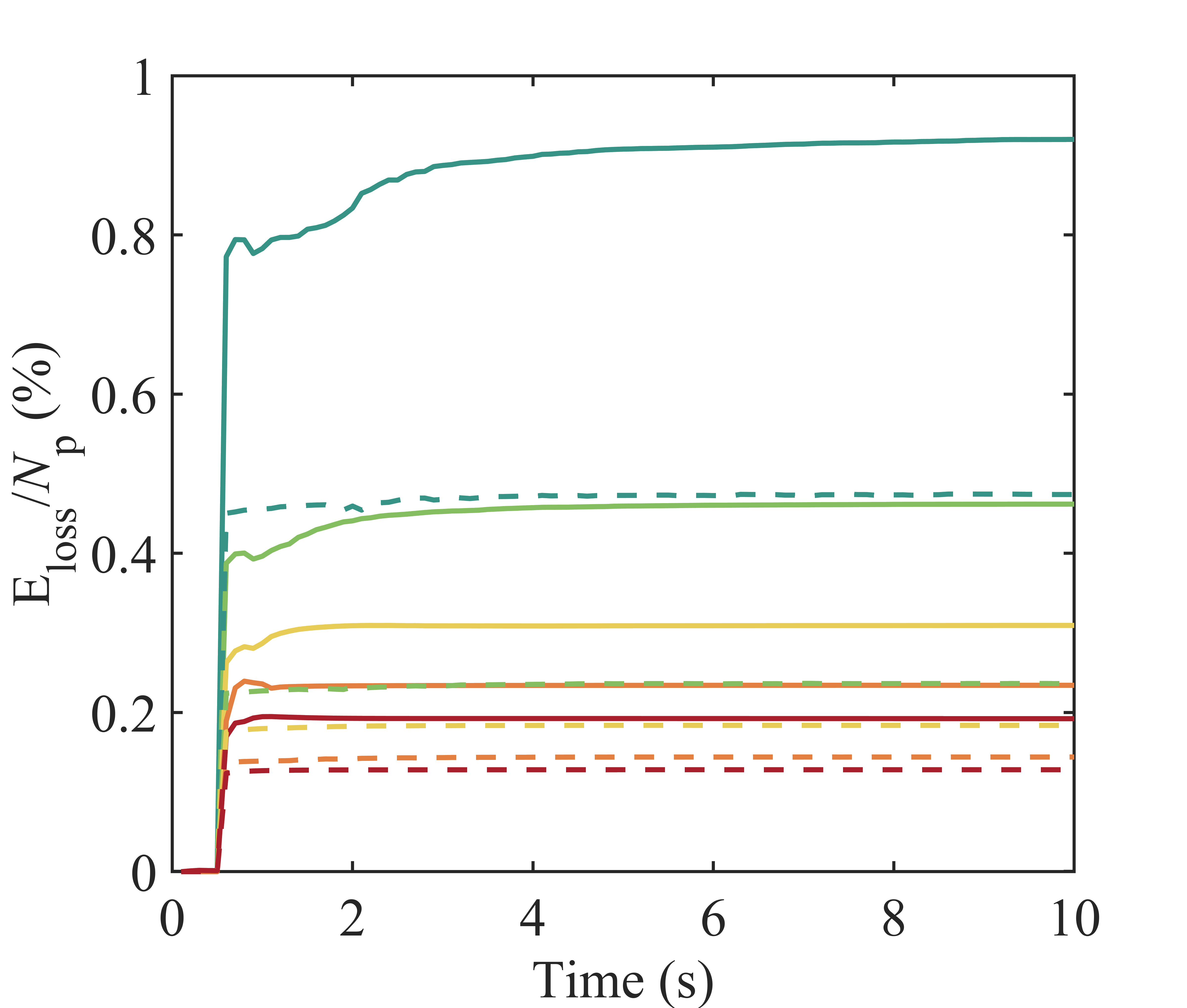}
\par

(b) Mechanical energy loss normalized by the number of particles.
\par

\caption{Mechanical energy loss of rigid and flexible particle-filled shells.}

\label{fig:4}
\end{figure}

Figure 4(b) further examines the effect of particle number by showing the mechanical energy loss normalized by the number of particles \emph{E}\textsubscript{loss}/\emph{N}\textsubscript{p}. For both rigid and flexible shells, \emph{E}\textsubscript{loss}/\emph{N}\textsubscript{p} decreases with increasing filling ratio, indicating a lower average reduction in mechanical energy per particle as the granular assembly becomes denser. For the rigid shell, the energy loss is associated with inelastic collisions and friction among the enclosed particles. Although increasing the particle number can enhance overall energy loss through mechanisms associated with the mean free path effect \cite{ref27,ref28}, the present results indicate that the average mechanical energy loss per particle decreases as particle motion becomes increasingly constrained. Moreover, \emph{E}\textsubscript{loss}/\emph{N}\textsubscript{p} remains consistently higher for the flexible shell, suggesting that shell deformability influences energy transfer and the resulting mechanical energy loss beyond the effect of increasing particle number alone.

The particle rearrangements underlying the energy loss behavior observed in Fig. 4 are further examined using the non-affine displacement, which measures the deviation of a particle's motion from the best-fit local affine deformation defined by the average motion of its neighbors. For a particle \emph{i}, it is computed as

\begin{equation}
\label{eq:12}
D_{\min}^{2}(i)=\min_{\boldsymbol{F}_i}\frac1{N_i}\sum_{j=1}^{N_i}
\left|\boldsymbol{r}_{ij}(t+\Delta t)-\boldsymbol{F}_i\boldsymbol{r}_{ij}(t)\right|^2
\end{equation}

where \emph{N\textsubscript{i}} denotes the set of neighboring particles of particle \emph{i}, \emph{{r}\textsubscript{ij}}(\emph{t}) is the relative position vector from particle \emph{i} to its neighbor \emph{j} at time \emph{t}, and \emph{{F}\textsubscript{i}} is the optimal local affine transformation that minimizes the squared deviations, obtained via standard least{-}squares methods. The non{-}affine displacement is evaluated at the final time step, providing a measure of the cumulative local rearrangements of particles during the impact process.

Figure 5 shows the spatial evolution of \emph{D}\textsubscript{min}/\emph{r}\textsubscript{p} for rigid and flexible shells at filling ratios of 10\% and 50\%. Here, \emph{D}\textsubscript{min} is the square root of the non{-}affine displacement $D_{\min}^2$, and \emph{r}\textsubscript{p} is the radius of the filling particles. The ratio \emph{D}\textsubscript{min}/\emph{r}\textsubscript{p} is therefore used as a dimensionless measure of local particle rearrangement. Three representative times, \emph{t} = 1.0, 5.0, and 10.0 s are selected, corresponding to a stage with clear shell deformation, the rebound stage, and a later post{-}impact stage, respectively. For clarity, only particles on one side of the plane \emph{y} = \emph{y}\textsubscript{c} are shown, where \emph{y}\textsubscript{c} is the \emph{y}{-}coordinate of the shell center.

The distributions of \emph{D}\textsubscript{min}/\emph{r}\textsubscript{p} show a clear dependence on both filling ratio and shell flexibility. Compared with a filling ratio of 10\%, both rigid and flexible shells exhibit smaller non-affine displacements at a filling ratio of 50\%, indicating that denser packing constrains relative particle rearrangement. Furthermore, at a filling ratio of 50\%, the flexible shell exhibits smaller non-affine displacements than the rigid shell, indicating less local rearrangement within the densely packed particle assembly. This difference is related to the different responses of the shell boundaries during impact. The flexible shell deforms under impact, allowing the densely packed particles to move with the changing boundary geometry and reducing relative rearrangement among neighboring particles. Nevertheless, the rigid shell maintains a fixed geometry, impact-induced particle motion is accommodated more through relative movement within the granular assembly, resulting in larger non-affine displacements.

\begin{figure}[!t]
\centering

\includegraphics[width=0.94\linewidth]{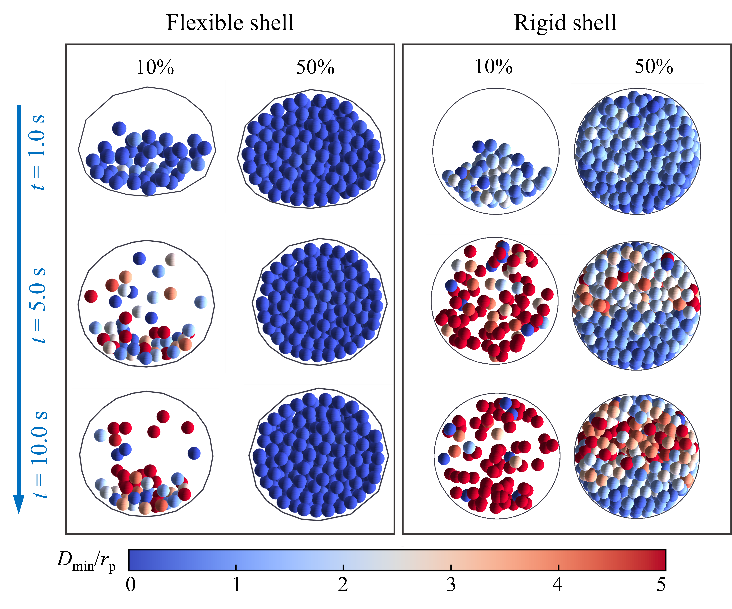}
\par

\caption{Evolution of \emph{D}\textsubscript{min}/\emph{r}\textsubscript{p} for particles inside rigid and flexible shells at filling ratios of 10\% and 50\% at \emph{t} = 1.0, 5.0, and 10.0 s.}

\label{fig:5}
\end{figure}

Moreover, the reduction in \emph{D}\textsubscript{min}/\emph{r}\textsubscript{p} at higher filling ratios does not imply a corresponding reduction in the overall mechanical energy loss. At low filling ratios, particles have greater freedom to rearrange, but fewer particles participate in particle--particle interactions. At high filling ratios, denser packing constrains the relative motion of individual particles, while more particles can participate in particle--particle and particle--shell interactions. Therefore, the total mechanical energy loss can remain high even when local non-affine displacement is reduced. For flexible shells, boundary deformation and shell damping further influence the impact response, while the changing shell geometry modifies particle confinement and particle--shell interactions. These observations are consistent with the trends in Fig. 4: the mechanical energy loss normalized by the number of particles decreases with increasing filling ratio, whereas the overall mechanical energy loss remains high, particularly for the flexible shell.

Finally, the ratio of elastic strain energy stored in the flexible shell to the total mechanical energy loss is evaluated at different filling ratios. For filling ratios of 10\%, 20\%, 30\%, 40\%, and 50\%, the corresponding ratios are 7.52\%, 7.35\%, 7.27\%, 6.06\%, and 3.37\%, respectively. The decreasing ratio indicates that elastic energy storage in the shell becomes less significant relative to the overall energy loss as the filling ratio increases. At low filling ratios, the sparse granular assembly allows greater shell deformation and elastic energy storage. As the filling ratio increases, the denser particle assembly constrains shell deformation and provides more opportunities for energy dissipation through inter--particle collisions and friction. Hence, shell elastic energy storage plays a less dominant role, while particle-scale dissipation becomes more pronounced.

\subsection{Parametric study on the impact dynamics of particle-filled flexible shells on a rigid plane}

\begin{figure}[!t]
\centering

\includegraphics[width=0.94\linewidth]{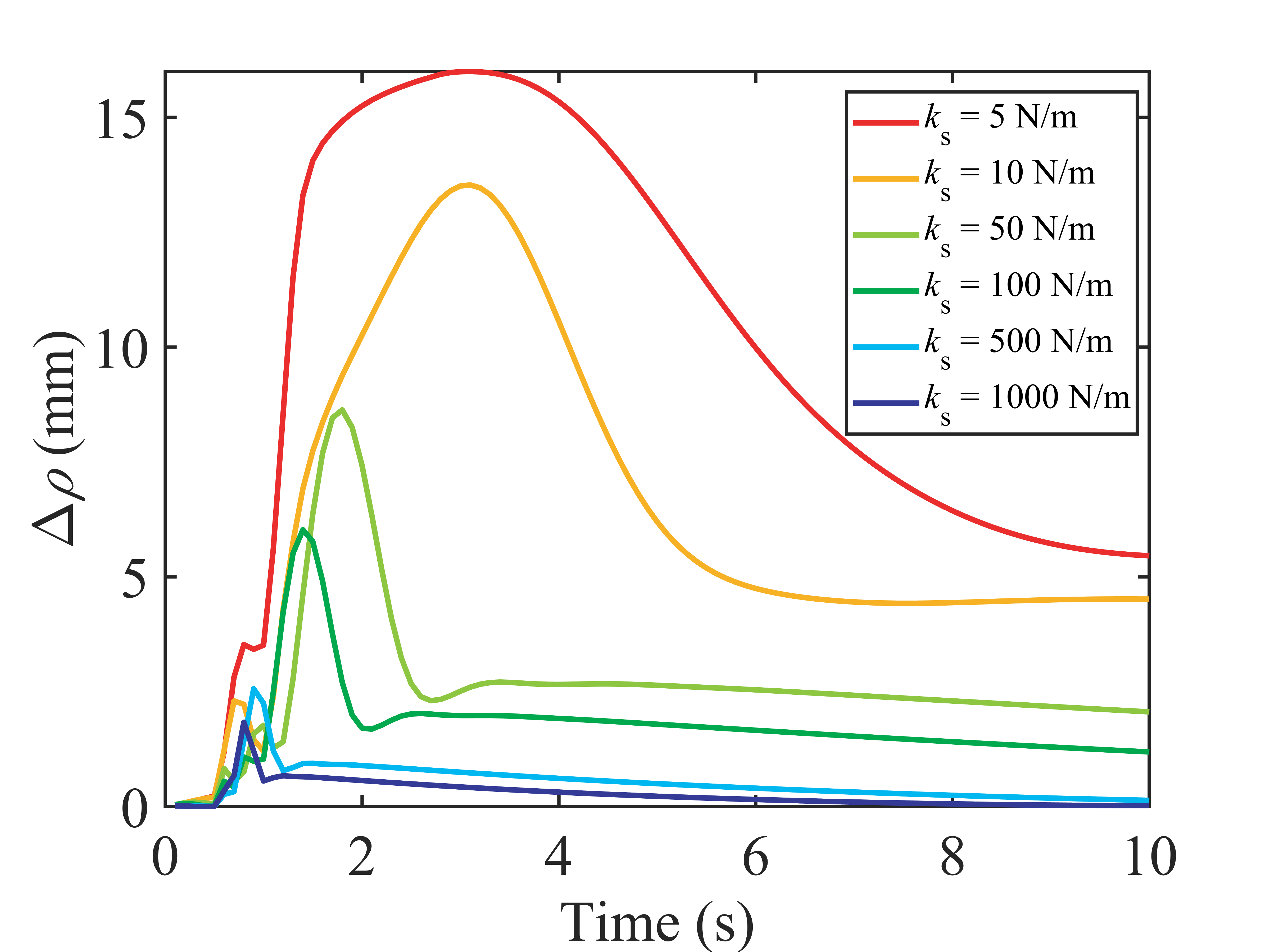}
\par

(a) Axial elongation.
\par

\includegraphics[width=0.94\linewidth]{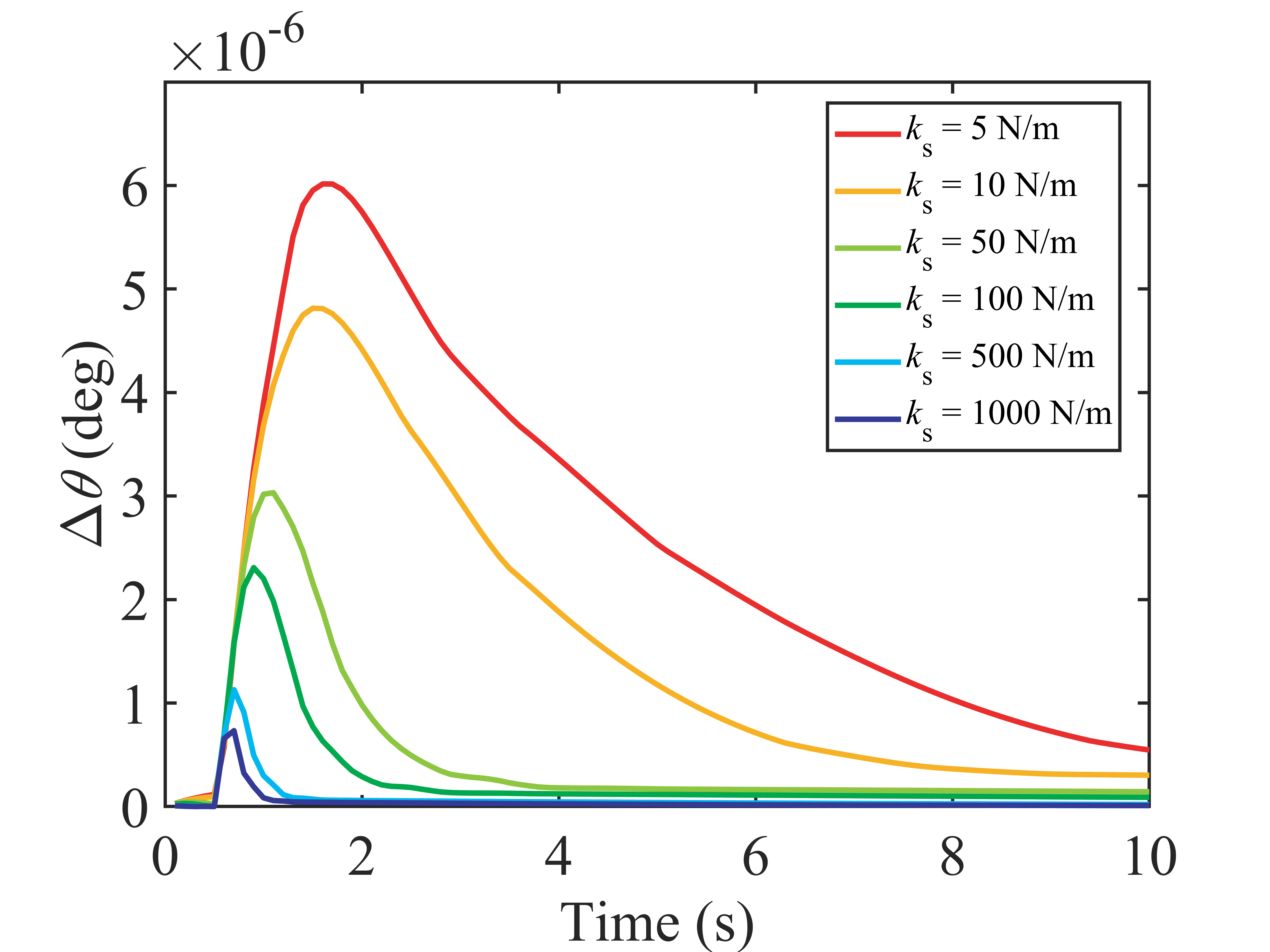}
\par

(b) Angular bending
\par

\caption{The deformation of the flexible shell during the impact process.}

\label{fig:6}
\end{figure}

This section examines how the shell stiffness and internal particle characteristics affect the impact dynamics and energy dissipation of particle{-}filled flexible shells. Each shells contains 300 particles with a filling ratio of 30\%, and impact a rigid plane. The values of the tensile stiffness \emph{k}\textsubscript{s} (see Eq. (2)) and bending stiffness \emph{k}\textsubscript{e} (see Eq. (4)) are assigned the same numerical values in their respective units to systematically vary the overall shell stiffness. All other simulation conditions are the same as those specified in Section III.A. Across all simulations, the total mechanical energy loss consistently exceeds 90\%, confirming the strong damping capability of the particle{-}filled shell system. The energy loss further increases with decreasing shell stiffness, exhibiting a trend analogous to that in Fig. 4(a), and is thus omitted for conciseness.

Figure 6 illustrates typical shell deformation patterns during impact. Since \emph{k}\textsubscript{s} and \emph{k}\textsubscript{e} have the same numerical values in their respective units in all cases, only \emph{k}\textsubscript{s} is labeled in Fig. 6 for clarity. The axial elongation (Fig. 6(a)) increases significantly as stiffness decreases, whereas angular bending (Fig. 6(b)) remains negligible, on the order of 10\textsuperscript{{-}6} deg. The axial deformation increases significantly as shell stiffness decreases, whereas the mean change in the dihedral angle remains small. For soft shells, the deformation is more pronounced during impact. In the early stage, the shell deformation buffers the impact load and redistributes the impact energy. As deformation increases, geometric nonlinearity becomes more significant, and the shell does not fully recover its initial shape within the simulated impact duration. Moreover, the extended contact duration between the flexible shell and the rigid substrate allows continuous interaction between the shell and the enclosed particles, further promoting energy dissipation. As illustrated in Fig. 1, for the softest case (\emph{k}\textsubscript{s} = 5 N/m), the shell bottom is compressed against the surface while the top experiences tensile stretching, yielding significant axial deformation. The deformation reaches its maximum around \emph{t} = 3.0 s. Although the shell subsequently rebounds, it does not fully recover its initial shape after rebound, suggesting that some elastic energy remains stored in the deformed shell. Together with energy dissipation and interactions with the enclosed particles, this contributes to the reduced rebound velocity.

Figure 7 shows the relative trajectories of selected particles within the shell for three stiffnesses combinations, with \emph{k}\textsubscript{s} = 5, 50, 500 N/m, and corresponding \emph{k}\textsubscript{e} = 5, 50, 500 N\ensuremath{\cdot}m, respectively. The trajectory colors gradually change from blue to red, indicating the temporal progression of particle motion from the start to the end of impact. Circles and squares denote the starting and ending positions, respectively. For the softest shell (\emph{k}\textsubscript{s} = 5 N/m), particle trajectories are long but largely return to their initial positions, following the shell's compression and recovery. This indicatess that the compliant shell absorbs most of the impact energy through deformation, guiding particles in quasi{-}synchronous motion and promoting local rearrangements rather than large{-}scale translations. At intermediate stiffness (\emph{k}\textsubscript{s} = 50 N/m), shell deformation is reduced and relative particle motion increases, though displacements remain mostly localized. For the stiffest shell (\emph{k}\textsubscript{s} = 500 N/m), shell deformation is minimal, and the impact impulse is transmitted almost directly to the particles, resulting in higher overall translations and partial rebound.

\begin{figure*}[!t]
\centering

\includegraphics[width=0.94\linewidth]{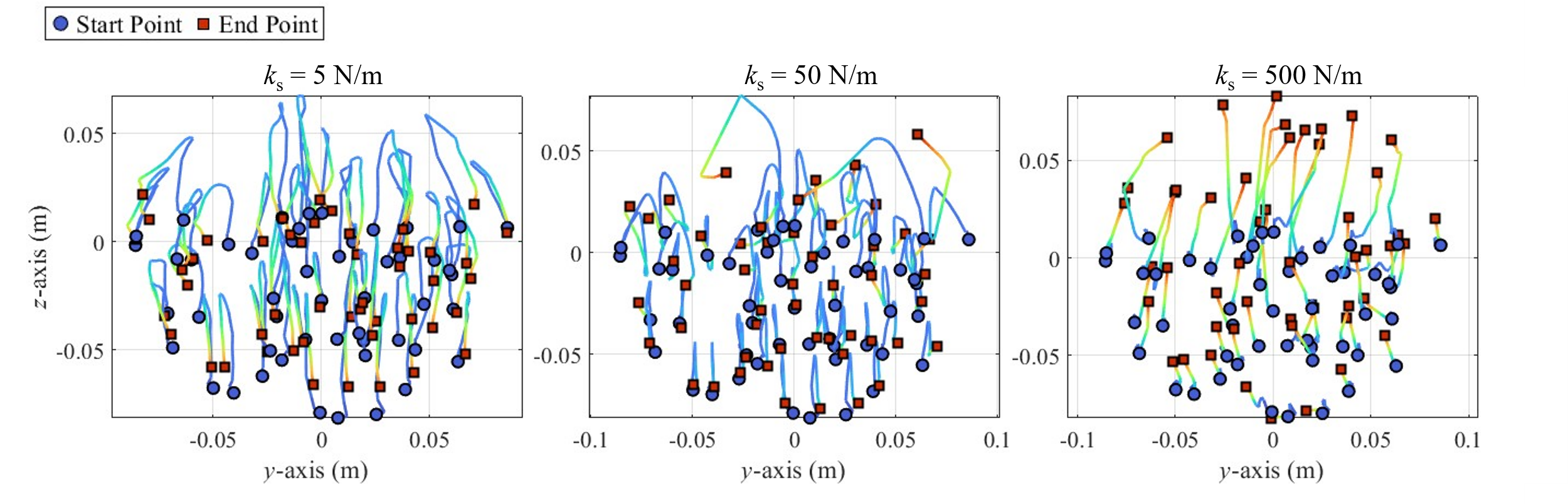}
\par

\caption{Relative trajectories of particles inside the shell during impact.}

\label{fig:7}
\end{figure*}

These trajectories illustrate a fundamental shift in the dominant energy absorption mechanism with shell stiffness: in soft shells, the shell itself absorbs most of the impact energy through large, nonlinear deformation, guiding internal particles in quasi{-}synchronous motion and enhancing frictional dissipation; in stiff shells, energy is transferred directly into the granular interior, producing stronger particle collisions and rebounds, and reducing overall dissipation efficiency.

A series of simulations are performed to examine the effects of particle-scale parameters on the overall impact response. The particle radius, friction coefficient, shape parameter, and Young's modulus are varied, while the filling ratio is maintained at 30\% and the total particle mass is kept constant. The shell stiffness parameters are set to \emph{k}\textsubscript{s} = 50 and 500 N/m, with corresponding \emph{k}\textsubscript{e} = 50 and 500 N\ensuremath{\cdot}m, respectively. All other parameters are consistent with the previous cases. As shown in Fig. 8(a), the restitution coefficient remains around 0.20 for the softer shell and 0.25 for the stiffer one, showing only a slight decrease with smaller particles. According to Kusumoto et al. \cite{ref27}, the energy dissipation in rigid particle{-}filled shells scales with \emph{Nr}\textsuperscript{2}, where \emph{N} is the number of internal particles and \emph{r} their radius. This relationship implies that systems with larger \emph{Nr}\textsuperscript{2} experience stronger energy loss and thus a lower restitution coefficient. A similar tendency is observed in the present flexible{-}shell system: as \emph{Nr}\textsuperscript{2} increases for particle radii of 1.5, 1.0, 0.75, and 0.5 cm, the restitution coefficient decreases slightly, indicating enhanced dissipation. This trend is consistent with the increased contribution of particle interactions as the particle size decreases. However, the variation in restitution coefficient is less pronounced than that reported for rigid shells. In the flexible-shell system, shell deformation modifies particle confinement and maintains the interaction between the particles and the deforming boundary during impact. The relatively small variation in the restitution coefficient suggests that the impact response of the flexible-shell system is influenced not only by particle-scale interactions but also by shell deformability.

\begin{figure}[!t]
\centering

\includegraphics[width=0.94\linewidth]{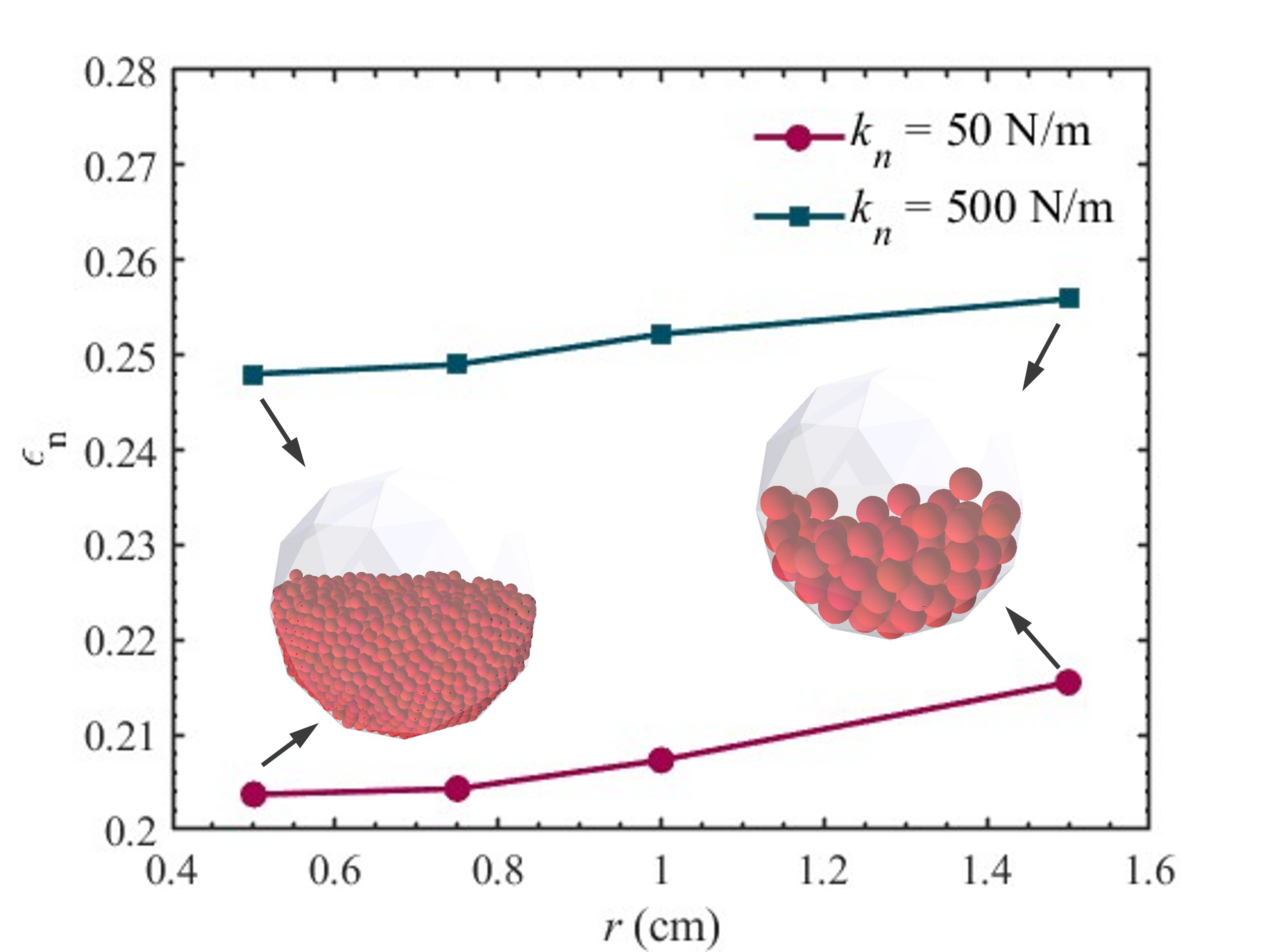}
\par

(a) Effect of particle radius under different shell stiffnesses.
\par

\includegraphics[width=0.94\linewidth]{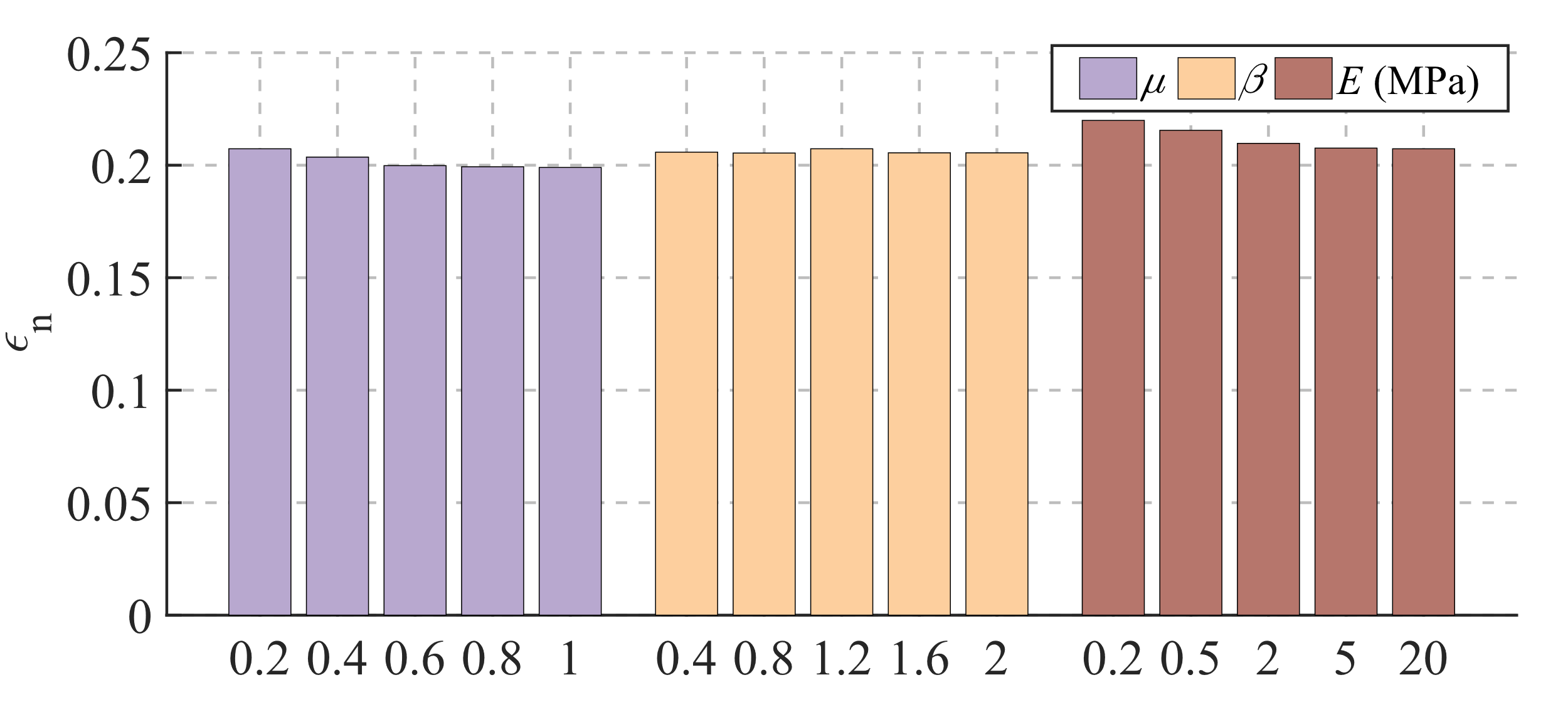}
\par

(b) Effect of friction coefficient \emph{\ensuremath{\mu}}, shape parameter \emph{\ensuremath{\beta}}, and Young's modulus \emph{E}.
\par

\caption{Effect of internal particle properties on the restitution coefficient of flexible shells.}

\label{fig:8}
\end{figure}

Figure 8(b) compares the effects of inter{-}particle friction coefficient \emph{\ensuremath{\mu}}, shape parameter \emph{\ensuremath{\beta}}, and Young's modulus \emph{E}. Increasing the friction coefficient slightly reduces the restitution coefficient, indicating enhanced energy dissipation through tangential contact and sliding friction. The shape parameter, which represents the rolling and torsional resistance introduced to account for particle non-sphericity, has a negligible effect on the overall impact response within the range considered. Increasing the particle Young's modulus also results in only a slight decrease in the restitution coefficient, suggesting that the impact response is relatively insensitive to particle stiffness over the investigated range.

To sum up, variations in particle radius, friction coefficient, shape parameter, and Young's modulus also have little influence on the energy loss of the shell. Under the same impact conditions and shell stiffness, the overall deformation mode is governed primarily by the mechanical response of the shell. Changes in particle properties mainly affect the internal dissipation processes through particle rearrangement, friction, and inelastic contacts, without significantly altering the overall shell deformation.

\subsection{Drag-reduction characteristics of particle-filled flexible shells impacting a granular bed}

Understanding how flexible shells interact with granular layers is challenging due to the interplay between shell elasticity, internal particle dynamics, and the granular medium's response. In this section, we analyze the drag reduction behavior of particle{-}filled flexible shells and explore the mechanisms governing impact energy dissipation and penetration. In the simulations, the filling ratio of particles inside the flexible shell ranges from 10\% to 50\%, while the total mass remains constant to ensure the same impact energy on the granular bed. The shell impacts a granular bed measuring 1 m \ensuremath{\times} 1 m in plan and 0.5 m in thickness, at a speed of 20 cm/s under a gravitational acceleration of 1\ensuremath{\times}10\textsuperscript{{-}4} m/s\textsuperscript{2}. The granular bed consists of spherical particles with a radius of 1 cm, a Young's modulus of 2.0\ensuremath{\times}10\textsuperscript{7} Pa, a friction coefficient \emph{\ensuremath{\mu}} of 0.2, and a shape parameter \emph{\ensuremath{\beta}} of 0.5. The granular bed is confined by rigid rectangular walls at the bottom and along its lateral boundaries. It is prepared by allowing the particles to settle under gravity until the translational speed of every particle falls below 10\textsuperscript{-10} m/s, and the magnitude of its angular velocity falls below 10\textsuperscript{-10} rad/s. These criteria are used to identify a mechanically stable configuration, which serves as the initial condition for the impact simulations. The shell stiffness is \emph{k}\textsubscript{s} = 50 \,N/m and \emph{k}\textsubscript{e} = 50 N\ensuremath{\cdot}m, respectively. All other simulation conditions remain identical to those described in Sec. III.A. Figure\,9 shows a cross{-}sectional view of a shell with a 40\% filling ratio forming a crater in the granular layer. Particle colors indicate horizontal velocity (red to the left, blue to the right). Upon initial contact, the shell slightly penetrates the granular bed, and the particles begin to move. As the shell continues to descend, the granular layer spreads sideways, forming a cavity behind the shell, with particles on either side moving in opposite directions. Their velocities gradually decrease as the crater transitions from a sharp indentation to a smoother profile.

\begin{figure*}[!t]
\centering

\includegraphics[width=0.94\linewidth]{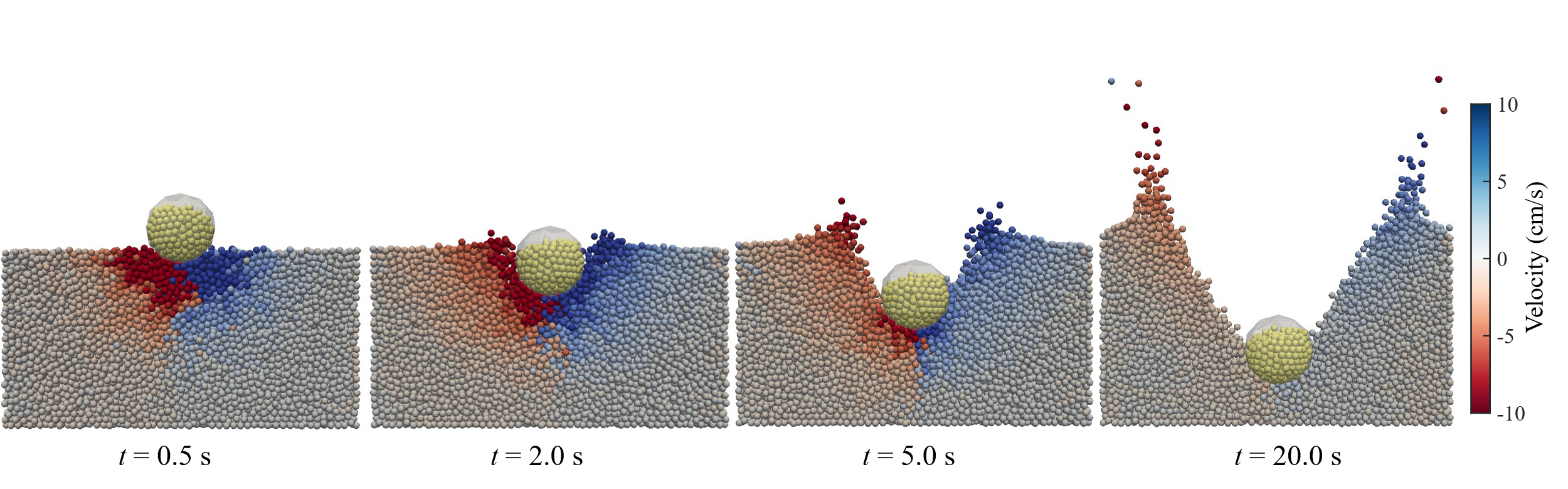}
\par

\caption{Flexible shell impact on the granular bed.}

\label{fig:9}
\end{figure*}

Figure 10(a) shows the axial elongation of the flexible shell when impacting the granular bed. Despite the shell's low stiffness, the axial stretching remains very small: at a 40\% filling ratio, the maximum elongation reaches only 0.6 mm and is barely visible in Fig. 9. When the same shell impacts a rigid plane (see Fig. 6(a)), axial elongation is significantly larger, highlighting the pronounced difference in mechanical response. Upon contact with the deformable bed, the bed deforms and the particles rearrange collectively, allowing the shell to penetrate into it rather than sustain the full impact load. This response buffers the impact and reduces the peak load transmitted to the shell. Within the shell, the enclosed particles interact with each other and with the shell wall, dissipating energy through frictional sliding and rearrangement. The curved geometry of the shell further resists bending and limits axial elongation. However, a rigid plane transmits the entire impact impulse directly to the shell, producing much higher axial stretching. Therefore, for impacts on the granular bed, most of the impact energy is dissipated through particle-scale interactions, both within the bed and inside the shell, and only a small fraction is stored elastically in the shell. The granular bed not only reduces the peak stress but also makes the load distribution across the shell more uniform, effectively protecting it from significant deformation even under identical impact energy.

\begin{figure}[!t]
\centering

\includegraphics[width=0.94\linewidth]{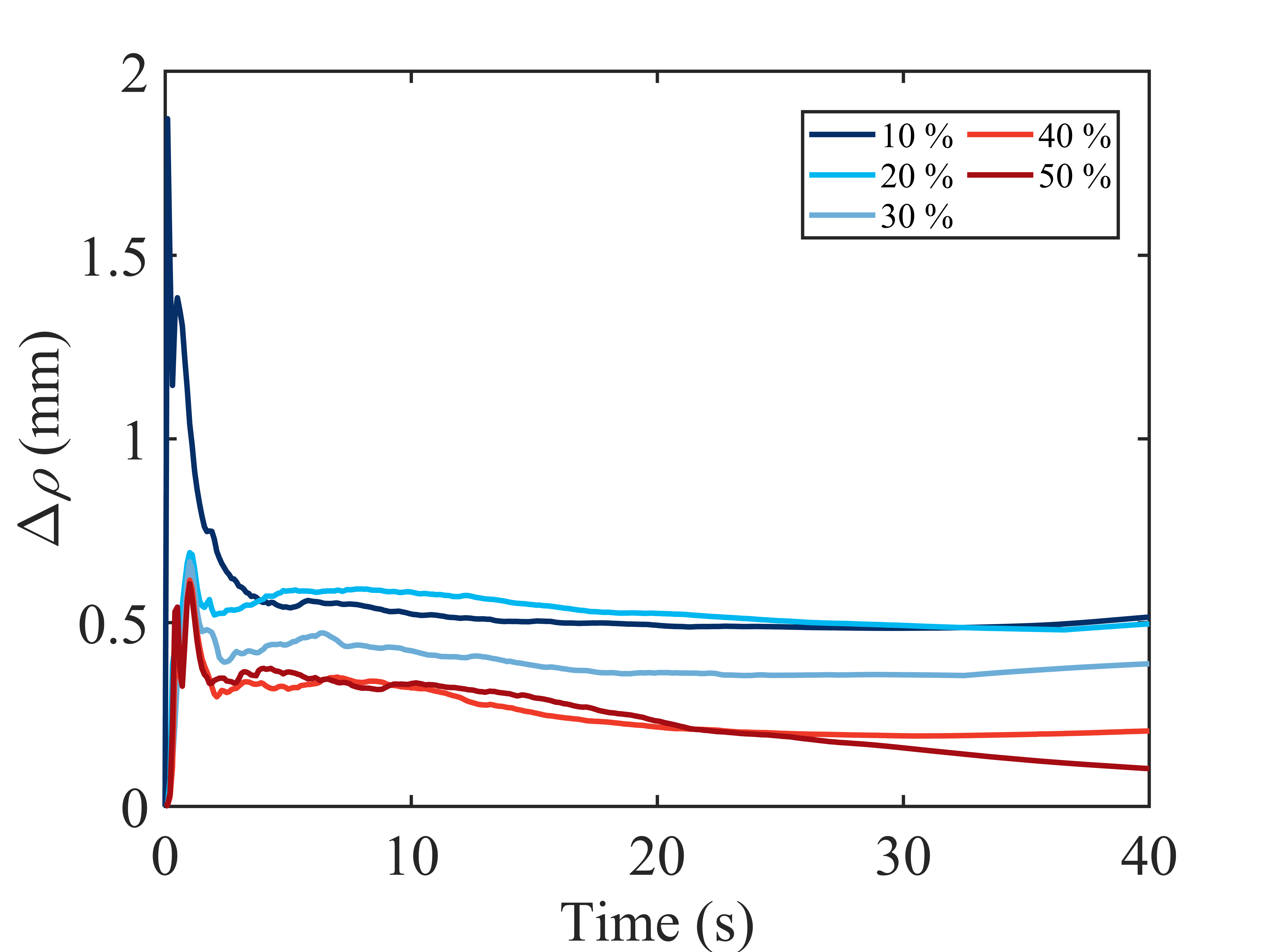}
\par

(a) Axial elongation.
\par

\includegraphics[width=0.94\linewidth]{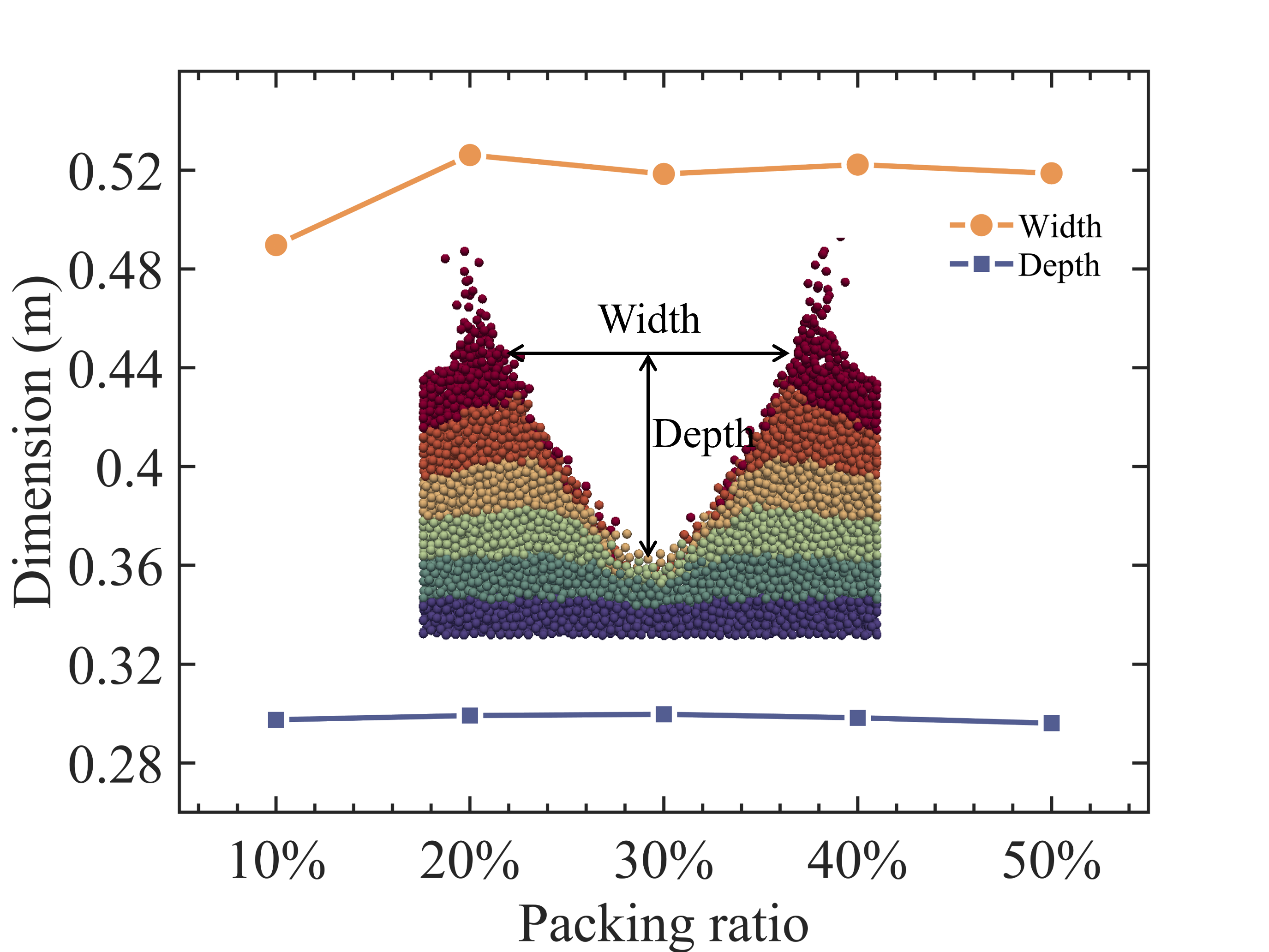}
\par

(b) Dimension of the crater.
\par

\caption{Impact characteristics of particle{-}filled flexible shells on a granular bed.}

\label{fig:10}
\end{figure}

Figure 10(b) summarizes the final crater dimensions for different filling ratios. The crater depth remains nearly unchanged, indicating that the impact response is relatively insensitive to the internal filling ratio under the same impact conditions. Comparatively, the crater width increases slightly with filling ratio. A higher filling ratio forms a denser internal particle assembly, which can distribute the impact load over a broader region of the deformable shell and thereby produce a slightly wider disturbance in the granular bed. At lower filling ratios, the internal particles are more sparsely distributed, resulting in a more localized load transmission and a narrower crater. Therefore, the relatively small variation in crater dimensions suggests that crater morphology is governed primarily by the external shell geometry and the impact conditions, while the internal particles mainly modify the transmission and dissipation of impact energy.

Under the same impact energy, the final penetration depth (i.e., the crater depth) of the flexible shell remains nearly unchanged across filling ratios, resembling the behavior of a rigid sphere. This suggests that once shell deformation saturates, the overall response is dominated by the granular resistance rather than shell compliance. To investigate how impact velocity affects this behavior, additional simulations are conducted by releasing shells from different heights. Figure 11(a) presents the relationship between the instantaneous penetration depth and shell velocity during impact, from initial contact to complete stop. Both quantities evolve with time, and each point on the curve represents the penetration depth and corresponding velocity at a given time. Circles represent the simulation results, while dashed lines show piecewise fits using an exponential function for the early stage and a linear function for the late stage, connected smoothly via a sigmoidal transition. Shell motion exhibits two stages: an initial rapid deceleration followed by a slower, approximately linear decrease in velocity. In the early stage, as the shell penetrates into an initially undeformed granular layer, more particles are gradually mobilized and contribute to the resistance. This results in a rapidly increasing force with penetration depth, causing the shell velocity to decrease approximately exponentially with increasing penetration depth. Once the local particle rearrangement reaches a quasi{-}steady configuration, the number of actively moving particles stabilizes. At this point, additional penetration no longer produces a rapidly increasing resistance, and the shell decelerates at a nearly constant rate, resulting in an approximately linear decrease in velocity with penetration depth.

Figure 11(b) shows the power{-}law relationship between the final penetration depth \emph{\ensuremath{\delta}} and drop height \emph{H}, with \emph{\ensuremath{\delta}} \ensuremath{\propto} \emph{H}\textsuperscript{0.18}. For rigid solid spheres impacting granular layers, previous experiments and models based on the Poncelet{-}type resistance law typically give \emph{\ensuremath{\delta}} \ensuremath{\propto} \emph{H}\textsuperscript{1/3}, reflecting the combined effects of depth-dependent quasi-static resistance and velocity-dependent inertial drag. The smaller exponent obtained for particle-filled flexible shells indicates that the penetration depth is less sensitive to impact velocity. This difference arises from the different impact response of flexible shells, in which shell deformation and internal particle rearrangement absorb and redistribute impact energy and momentum before they are transferred to the granular bed. Therefore, the relative influence of inertial effects on the final penetration depth is reduced, while depth-dependent quasi-static resistance plays a more dominant role. These results demonstrate that the deformability of the shell modifies the penetration response and its scaling with drop height.

\begin{figure}[!t]
\centering

\includegraphics[width=0.94\linewidth]{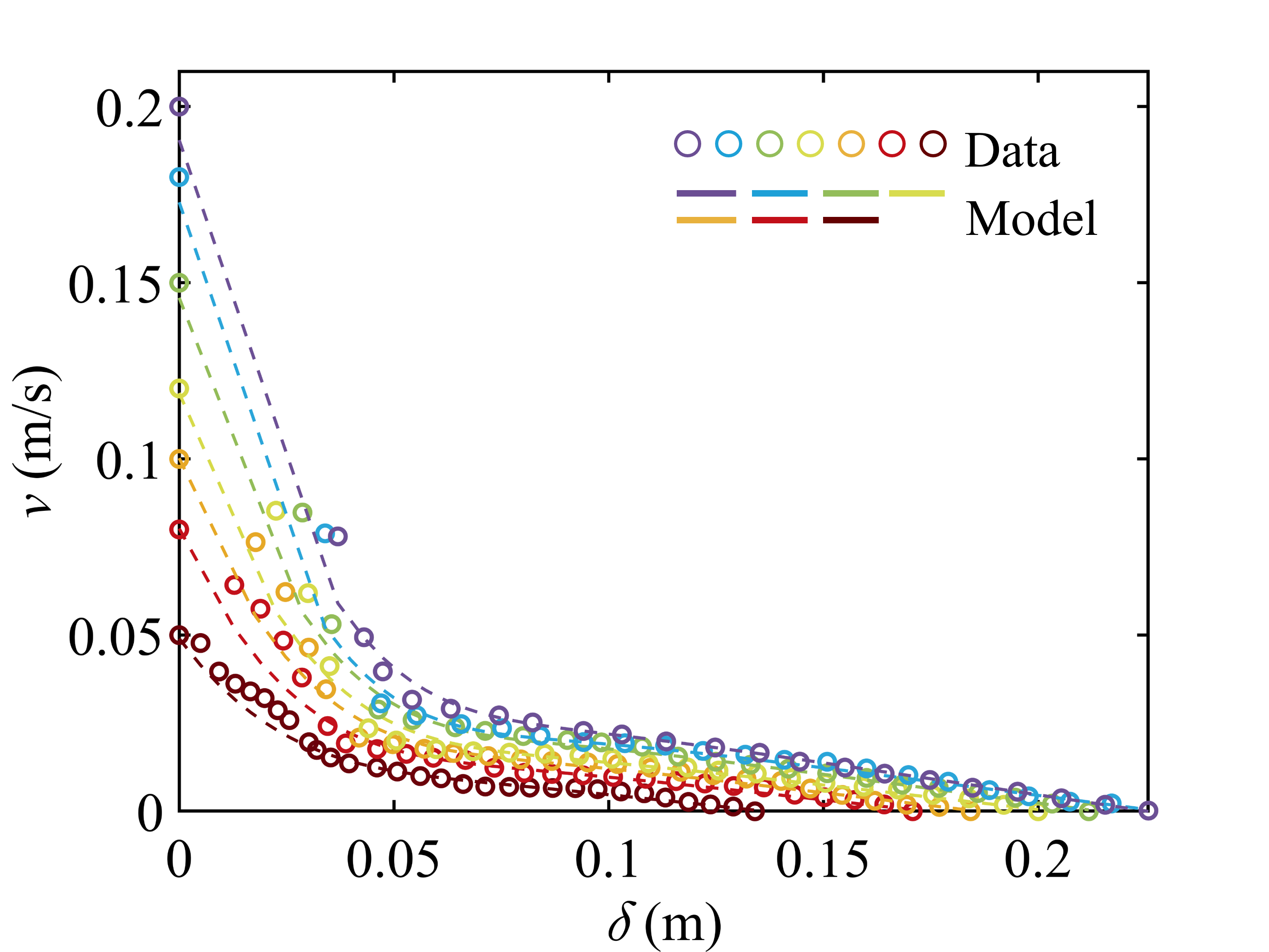}
\par

(a) Penetration depth{-}velocity curves.
\par

\includegraphics[width=0.94\linewidth]{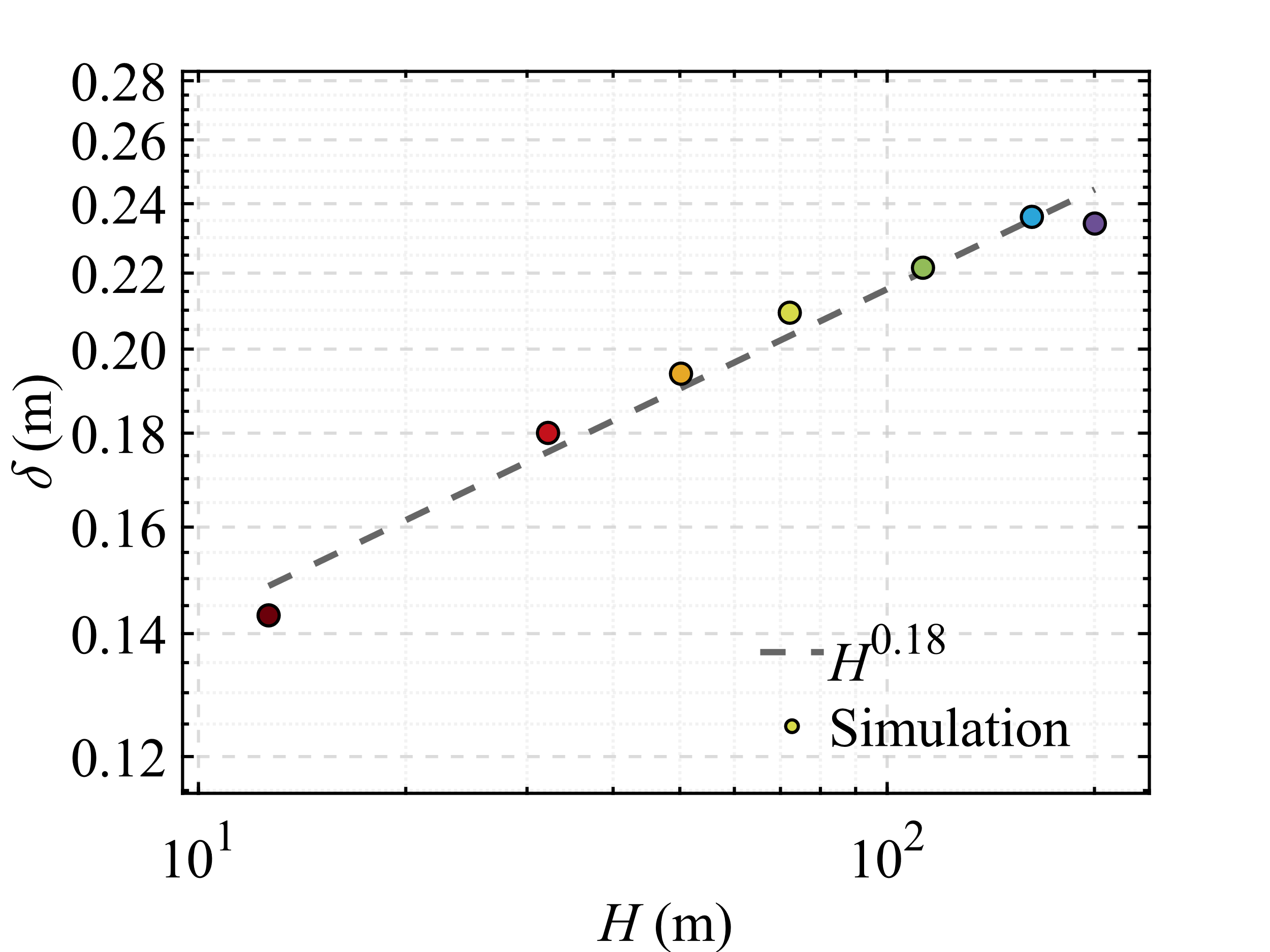}
\par

(b) Penetration depth \emph{\ensuremath{\delta}} versus drop height \emph{H}.
\par

\caption{Penetration dynamics of particle{-}filled flexible shells impacting a granular bed.}

\label{fig:11}
\end{figure}

\section{Conclusions}

This study investigates the rebound suppression mechanisms and impact response of particle--filled flexible shells during low--velocity impacts under microgravity. A coupled model integrating a spring--mass shell formulation with the discrete element method is developed to describe the interactions between shell deformation and internal particle dynamics. The flexible shell is represented by a triangular spring--mass mesh that captures tensile and bending deformations, while particle--particle, particle--shell, and shell--external medium contacts are considered. The model is applied to investigate the impact responses of particle--filled flexible shells on rigid planes and granular beds.

Comparative simulations show that the calculated mechanical energy loss ratio exceeds 90\% for flexible shells across the investigated filling ratios and shell stiffnesses, compared with 47\% to 65\% for rigid shells. The energy loss ratio generally increases with particle filling ratio. This enhanced energy loss is associated with shell deformation, shell damping, and internal particle interactions. Shell deformation prolongs contact and modifies particle confinement, maintaining particle--shell interactions and reducing rebound. For flexible shells, the energy loss ratio increases only modestly with filling ratio, while the energy loss normalized by particle number decreases as particle motion becomes increasingly constrained. Moreover, variations in particle radius, Young's modulus, friction coefficient, and shape parameter have only minor effects on the restitution coefficient, indicating that rebound suppression is relatively insensitive to these particle properties within the investigated ranges.

When impacting a granular bed, the flexible shells undergo less axial deformation than during collisions with a rigid plane, exhibiting a transient stiffening-like response. This behavior is associated with the coupled dynamics of the shell, internal particles, and granular bed, which redistribute impact forces and allow particle rearrangement to accommodate part of the axial loading. The shell curvature also influences the deformation geometry, while particle motion in the granular bed redistributes impact momentum. During penetration, the shell velocity decreases rapidly during the initial stage under strong granular resistance, followed by a slower decrease in velocity. The final penetration depth follows a power-law relationship with drop height, with an exponent of 0.18, lower than the classical 1/3 exponent reported for rigid solid spheres. This lower exponent indicates that penetration depth is less sensitive to impact velocity, consistent with a reduced contribution of velocity-dependent inertial resistance. Shell deformation and internal particle rearrangement redistribute impact energy and momentum before they are transmitted to the granular bed, thereby weakening its inertial response and altering the penetration scaling compared with rigid solid spheres.

The present study considers only monodisperse spherical particles. The effects of particle size distribution and irregular particle geometry, as well as possible segregation in heterogeneous particle assemblies are not considered. Although rolling and torsional resistances are introduced through a shape parameter, the multiple contact points associated with non-spherical particles are not explicitly resolved. Future work will investigate the effects of particle size distribution and particle shape on impact response and energy dissipation.

\bibliographystyle{IEEEtaes}

\bibliography{references}

\begin{biography}[{\includegraphics[width=1in,height=1.25in,keepaspectratio]{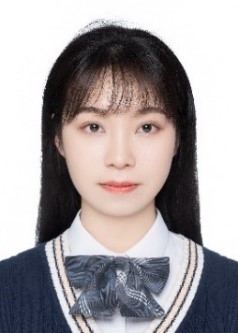}}]{Tongge Wen}

is currently an Assistant Professor at Xi’an Jiaotong University. She received her Ph.D. degree in Control Science and Engineering from Beijing Institute of Technology, in 2024. Her current research interests include multiscale granular system dynamics.

\end{biography}

\begin{biography}[{\includegraphics[width=1in,height=1.25in,keepaspectratio]{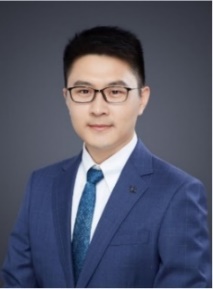}}]{Xiangyuan Zeng}

is currently a Professor and Ph. D supervisor in Beijing Institute of Technology. He received his Ph.D. degree in mechanics from Tsinghua University in 2013. His current research interests include landing dynamics over small bodies, granular matter dynamics, multi-field coupling entry dynamics of meteoroids and optical-aided navigation. He serves as Associate Editors for the COSPAR journal Advances in Space Research and the journal Astrodynamics.

\end{biography}

\begin{biography}[{\includegraphics[width=1in,height=1.25in,keepaspectratio]{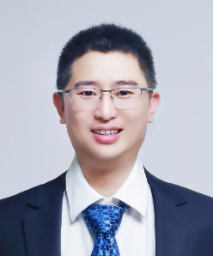}}]{Guang-Kui Xu}

is currently a Professor and Ph. D supervisor in Xi’an Jiaotong University. He received his Ph.D. degree in mechanics from Tsinghua University in 2011. His current research interests include multiscale modeling and experimental mechanics of complex physical systems.

\end{biography}

\begin{biography}[{\includegraphics[width=1in,height=1.25in,keepaspectratio]{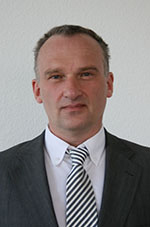}}]{Thorsten Pöschel}

is Full Professor at the Institute of Multiscale Simulation and Director of the Institute at Friedrich-Alexander-Universität Erlangen-Nürnberg (FAU), Erlangen, Germany. He received the Dr.rer.nat. degree in theoretical physics from Humboldt-Universität zu Berlin, Berlin, Germany, in 1989. His research interests include multiscale modeling of granular and particulate systems, fluid mechanics, statistical physics and kinetic theory, with applications to engineering and physical systems.

\end{biography}

\begin{biography}[{\includegraphics[width=1in,height=1.25in,keepaspectratio]{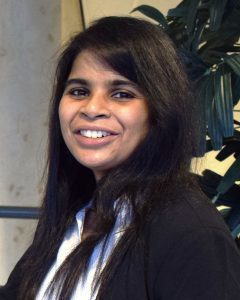}}]{Sudeshna Roy}

is currently working at Daiichi Sankyo Europe GmbH and serves as a Guest Lecturer at Friedrich-Alexander-Universität Erlangen-Nürnberg, Germany. She received her Ph.D. degree from the University of Twente, Netherlands, in 2018. Her research focuses on the process simulation of pharmaceutical processes for the stabilization of antibody-drug conjugates (ADCs), including freezing and lyophilization, as well as multiscale modeling, continuum and discrete simulation of particulate systems, and granular mechanics.

\end{biography}

\begin{biography}[{\includegraphics[width=1in,height=1.25in,keepaspectratio]{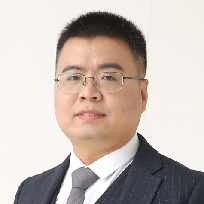}}]{Chengfei Yue}

(Member, IEEE) received the B.E. degree from the Harbin Institute of Technology, Harbin, China, in 2013, and Ph.D. degree in electrical and computer engineering from the National University of Singapore, Singapore, in 2019. He is currently a Professor with the Harbin Institute of Technology Shenzhen, Shenzhen, China. He has authored and coauthored more than 70 technical papers in international refereed journals and conferences. His current research interests include spacecraft dynamics and control,on-orbit service and mega-constellation control. He is a committee member of the Committee of Space Intelligence, Chinese Society of Space Research, and steering committee member of IFAC TC 7.3. He is also the NOC Chair of IFAC ACA 2025.

\end{biography}

\end{document}